%% file: main.tex
\PassOptionsToPackage{hyphens}{url}
\documentclass[camera,letterpaper,nomarginnotes,nonarrowgutter]{jpaper}

\usepackage{fancyhdr}
\usepackage{amsmath}
\usepackage{xcolor}
\usepackage[numbers,sort&compress]{natbib}
\usepackage{graphicx}
\usepackage[colorlinks=true,urlcolor=blue,citecolor=blue,linkcolor=blue]{hyperref}

\usepackage{tikz}
\usetikzlibrary{arrows.meta,calc,fit}
\usepackage{pgfplots}
\pgfplotsset{compat=1.18}
\usepgfplotslibrary{groupplots}
\usepackage{xspace}
\usepackage{array}
\usepackage{colortbl}
\usepackage{diagbox}
\usepackage{stfloats}

\newenvironment{draft}{}{}
\newcommand{\pf}[1]{#1}
\newcommand{\hs}[1]{#1}
\newcommand{\chg}[1]{#1}
\newcommand{\circled}[1]{\tikz[baseline=(c.base)]\node[circle, fill=black, text=white,
  inner sep=0pt, minimum size=8.5pt, font=\fontfamily{phv}\fontsize{6}{6}\selectfont\bfseries](c){#1};}
\newcommand{\fifoPi}{\texttt{SCHED\_FIFO} [$\pi_{0.5}\,{>}\,\mathrm{rest}$]\xspace}
\newcommand{\fifoSlamPi}{\texttt{SCHED\_FIFO} [$\mathrm{SLAM}\,{>}\,\pi_{0.5}\,{>}\,\mathrm{rest}$]\xspace}

\input{sections/numbers}

\makeatletter\g@addto@macro{\UrlBreaks}{\do\-}\makeatother

\title{Phoenix: Cooperative CPU-GPU Scheduling with \\
Automatic Deadline Discovery for Reliable Physical AI Pipelines}

\author{
    Vlad-Petru Nitu$^1$ \hspace{0.5em}
    Konstantinos Kanellopoulos$^1$ \hspace{0.5em}
    Spiros Galanopoulos$^1$ \hspace{0.5em}
    Harsh Songara$^1$ \vspace{0.2em} \\
    Ganesh Ananthanarayanan$^2$ \hspace{0.5em}
    Xenofon Foukas$^2$ \hspace{0.5em}
    Bozidar Radunovic$^2$ \hspace{0.5em}
    Onur Mutlu$^{1,3}$ \vspace{0.5em} \\
    \normalsize{
        $^1$ETH Z\"urich \hspace{0.5em} $^2$Microsoft Research \hspace{0.5em} $^3$New York University
    }
}

\begin{document}

\maketitle

\thispagestyle{plain}
\pagestyle{plain}

\input{sections/abstract}
\input{sections/intro}
\input{sections/motivation}
\input{sections/overview}

\input{sections/design}
\input{sections/methodology}

\input{sections/evaluation}

\input{sections/related}

\input{sections/conclusion}

\bibliographystyle{unsrt}
\setlength{\bibsep}{0.25ex}
\bibliography{references}

\end{document}

%% file: sections/numbers.tex
\newcommand{\motAloneMs}{196}

\newcommand{\motDefShareMiss}{98--100}

\newcommand{\wcPhxSucc}{95.5}

\newcommand{\wcBothSucc}{86.7}
\newcommand{\wcPiTopSucc}{93.4}

\newcommand{\wcPhxGapPiTop}{2.1}

\newcommand{\wcPhxSlam}{1.8--2.0}
\newcommand{\wcBothSlam}{0.2--0.3}

\newcommand{\wcUrgSucc}{95.9}
\newcommand{\wcUrgSlam}{1.3--2.0}
\newcommand{\wcPiTopSlam}{40--44}

\newcommand{\emPiTopMedian}{207.7}

\newcommand{\coruCpuDelay}{154}
\newcommand{\coruCpuSucc}{85.5}
\newcommand{\coruInjAtCpu}{76.6}

%% file: sections/abstract.tex
\begin{abstract}
A Physical AI system executes \emph{deadline-based pipelines} (e.g., sensing,
inference, actuation), where missing deadlines might lead to task failure.
\chg{A pipeline runs on a \emph{heterogeneous CPU-GPU system} (a system whose CPUs, GPUs, and memory
serve several co-running workloads), where scheduling decides whether
the pipeline meets its deadline. Protecting every pipeline on a heterogeneous CPU-GPU system}
\chg{poses two key challenges.} First, the deadline of a pipeline depends on the robot, the task, and the scene and is hard
to infer, yet state-of-the-art deadline-aware schedulers require the developer
to set it manually.
Second, enforcing
a deadline requires coordination, yet CPU and GPU schedulers work independently
and rely on fixed priorities, which protect one pipeline at the expense of the
others.

We propose Phoenix, the \emph{first} cooperative CPU-GPU scheduler that
automatically discovers deadlines offline and enforces them online. Phoenix
employs two key ideas. First, it pauses the processes of each pipeline in
simulation and finds the largest injected
pause that preserves task success.
\chg{Because an injected pause costs at least as much task success as a co-running
workload that causes the same delay,}
Phoenix profiles each pipeline only \emph{once}. Second, it replaces priority
with per-pipeline \emph{slack}: online, a deadline manager uses this slack to
prioritize pipeline threads on the CPU, throttle memory-intensive best-effort
threads, and defer best-effort GPU kernels.

\chg{Phoenix is applicable to a heterogeneous CPU-GPU system on a robot, on an edge server, or
in the cloud. Without loss of generality, we evaluate Phoenix on an edge
server (an on-premise server with CPUs and GPUs), where the pipelines of
several robots share the CPUs, GPUs, and memory with best-effort workloads. Our edge server}
runs simulated robotic tasks
with vision-language-action (VLA), simultaneous localization and mapping
(SLAM), and best-effort workloads. Phoenix reduces late or dropped SLAM frames from \wcPiTopSlam\% (fixed VLA
priority) to \wcPhxSlam\%, and raises task success from \wcBothSucc\% (fixed
SLAM priority) to \wcPhxSucc\%. Discovered deadlines
lead to the same task success as manually set ones (89.8\% vs.\ 89.7\%).
Phoenix requires \emph{no} changes to the operating system kernel,
the GPU driver, or the robotics framework.
\end{abstract}

%% file: sections/intro.tex
\section{Introduction}
\label{sec:intro}

Robot foundation models (large models that are trained on data from many robots
and tasks) enable a robot to perform a new task from only a language
instruction~\cite{brohan2023rt2,kim2024openvla,black2024pi0,black2025pi05,octo2024,chi2023diffusionpolicy,zhao2023aloha}.
These models drive the emergence of \emph{Physical AI} systems, which already
run on commercial robots in homes, warehouses, and
factories~\cite{figure2025helix,deepmind2025geminiondevice}. A Physical AI
system must act in time, because the physical world changes while the system
computes (e.g., a robot must grasp a moving object before the object moves
away).
For each sensor input (a \emph{frame}), the robot needs to execute a sequence of
dependent stages: sensing (capturing the environment), model inference (computing the action), and actuation (executing the action).
A delay in any stage might make the resulting action obsolete, even when the prediction of the model is
accurate~\cite{black2025rtc,lin2018avarch,gog2022d3}. Therefore, the last stage must finish before an \emph{end-to-end
deadline}. We call such a sequence of stages a \emph{deadline-based
pipeline}~\cite{zhu2025urgengo}. A missed deadline risks a task failure or a lower task quality (e.g., a robot that moves too slowly).
We measure this risk with \emph{task success}, the fraction of attempts at a task
that the robot completes.

A Physical AI system can run its pipelines in three places: on the robot, on an
\chg{on-premise server with CPUs and GPUs, which we call an \emph{edge server}, or
in the cloud.} The three places trade computing power against distance to the
robot. On the robot, no network separates a pipeline from the robot, but
weight, cost, and power constraints rule out high-end
GPUs~\cite{adamopoulos2026robion,nvidia2025jetsonthor,pohland2026offload}. In
the cloud, computing power is plentiful, but the network latency reduces task
success~\cite{kehoe2015cloudrobotics,ichnowski2023fogros2,pohland2026offload}, and
camera images leave the facility, which is a privacy
risk~\cite{ahmad2026edgevlm}.
\chg{An edge server mitigates the drawbacks of both. First, unlike a robot, it
hosts high-end GPUs. Second, unlike the cloud, it reaches the robots over the
local network, which keeps the network latency low and the camera images
inside the facility.}

\chg{In all three places, a pipeline runs on a \emph{heterogeneous CPU-GPU system}: a system
whose CPUs, GPUs, and memory serve several co-running workloads. A robot runs
action inference next to localization. An edge server runs the pipelines of
several robots next to the other workloads of a facility. A cloud server
serves several robots, and the network delay consumes a part of each deadline,
which leaves less time for computation. Therefore, in all three places, scheduling decides whether each
pipeline meets its deadline.}

\chg{The scheduler that we propose, Phoenix, is applicable to a heterogeneous CPU-GPU system on
a robot, on an edge server, or in the cloud. Without loss of generality, we
evaluate Phoenix on an edge server, for two reasons. First, an edge server
has both \emph{intra-robot sharing} (among the pipelines of one robot, as on a
robot) and \emph{inter-robot sharing} (among several robots, as in the cloud).
Second, recent works serve robots from an edge
server~\cite{adamopoulos2026robion,dai2026kairos,lin2026reflex,pohland2026offload}.}
\chg{We leave the evaluation of Phoenix on a robot and in the cloud to future work.

A heterogeneous CPU-GPU system} runs two classes of workloads.
First, it runs several deadline-based pipelines, such as a
vision-language-action (VLA) pipeline that computes the actions of a robot
arm~\cite{black2025pi05,kim2024openvla} and a simultaneous localization and
mapping (SLAM) pipeline that tracks the position of a
robot~\cite{campos2021orbslam3}. Second, it runs \emph{best-effort workloads}
(workloads without a deadline), such as a large language model (LLM) that plans
the high-level steps of a task~\cite{ahn2022saycan}. A scheduler \emph{protects} a
pipeline if the outputs of the pipeline meet its deadline.
\chg{Protecting every pipeline on a heterogeneous CPU-GPU system poses two key challenges.}

\textbf{Challenge 1: The deadline of a pipeline depends on the task.} The
end-to-end deadline of a pipeline is \emph{not} known a priori.
It depends on many factors: the robot, its task, the actions that the robot
executes, and how fast the scene around the robot changes. In \S\ref{sec:mot:learn}, we build a \emph{delay-injection harness} for Physical AI simulators, and we analyze the
deadline across robots, tasks, and static and dynamic scenes. Our key finding is that the deadline varies by
32$\times$ across eight settings (from 50\,ms to 1.6\,s), and it changes for the
same model and the same task when only the scene changes.

Yet, existing deadline-aware schedulers do \emph{not} determine the deadline.
They expect the developer to set it manually (a \emph{manually set
deadline})~\cite{linux2026scheddeadline,zhu2025urgengo,blass2021rosllama,gog2022d3}.
This is a problem for two reasons. First, the developer must find the deadline
by trial and error on the robot, for every task. Second, an inaccurate deadline
is costly: a deadline that is too long reduces task success, and a deadline
that is too short takes CPU and GPU time from other workloads. Our insight is that this search does not need to
happen at run time. The deadline is a property of the robot, its \emph{group of tasks} (a set of
related tasks), and its environment, which rarely change after deployment. Thus, a
system can measure the deadline once per group of tasks, before deployment and
re-measure it only if the environment or the tasks change.

\textbf{Challenge 2: Enforcing a deadline requires coordination.} Even with a
known deadline, existing schedulers do \emph{not} protect every pipeline, for
two reasons. First, they manage each resource independently. A pipeline uses
the CPU, the GPU, and the memory, but a CPU
scheduler~\cite{linux2026sched7,min2026lavd,humphries2021ghost,ousterhout2019shenango}
and a GPU
scheduler~\cite{han2022reef,strati2024orion,coppock2025lithos,wu2023tgs,bai2020pipeswitch,ng2023paella}
each decide alone, and neither manages the shared caches and the memory
bandwidth~\cite{mars2011bubbleup,yun2013memguard,lo2015heracles,chen2019parties,fried2020caladan,bechtel2018deeppicar}.
Neither knows which pipeline a thread or a GPU request belongs to, or how much
of its deadline remains. Thus, protecting one resource is not enough: for example, as we show in \S\ref{sec:mot:schedulers}, with a
real-time CPU policy but default GPU sharing, a VLA pipeline misses
\motDefShareMiss\% of its deadlines. Second, they
order pipelines by \emph{fixed priorities} (priorities that the developer sets
and that do not change at run
time)~\cite{linux2026sched7,choi2021picas,enright2024paam,wang2024gcaps}, which
protect one pipeline at the expense of the others.

\begin{figure}[!h]
  \centering
  \input{figures/intro_overview}
  \caption{Overview of Phoenix.}
  \label{fig:intro:overview}
\end{figure}
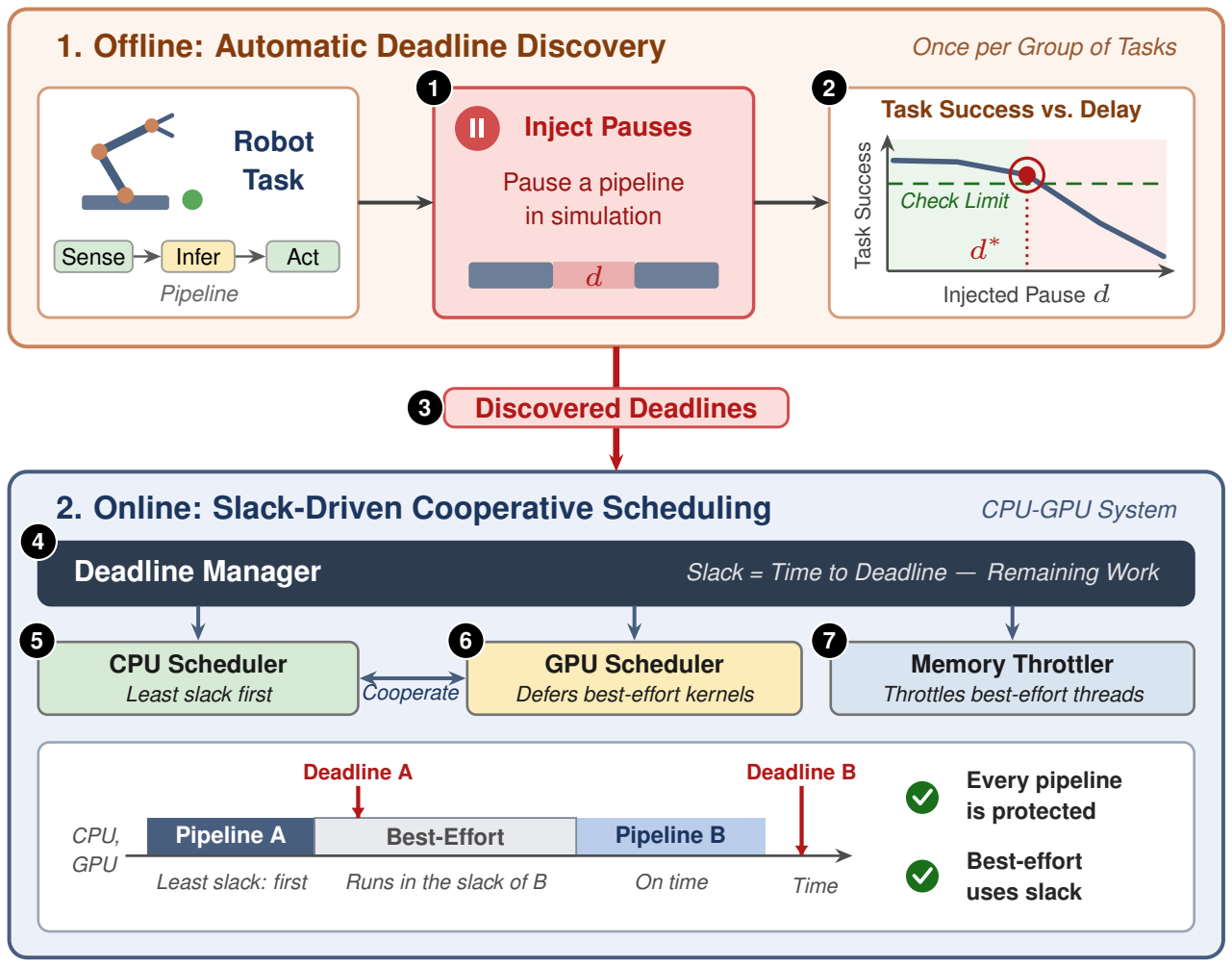

\textbf{Our goal} is to protect every deadline-based pipeline \chg{on a heterogeneous CPU-GPU system without manually set deadlines and without fixed priorities,} while
efficiently serving best-effort workloads. To this end, we propose Phoenix,
to our knowledge the \emph{first} cooperative CPU-GPU scheduler that
automatically discovers deadlines from task success offline and enforces them
online. Phoenix is \emph{cooperative} because its decisions on the CPU, the
memory, and the GPU follow the same per-pipeline deadlines, instead of each
resource being managed independently. Phoenix uses two key ideas, one for
each challenge (Figure~\ref{fig:intro:overview}).

\textbf{Key idea 1: Discover each deadline offline from task success.}
Phoenix pauses the processes of each pipeline offline and measures how task
success and \emph{task time} (the time that the robot needs for its task)
change under the resulting delay. An offline profiler
runs the task many times while it pauses the pipeline for increasing durations
(\emph{injected pauses}, \circled{1}), and applies a success check to each
duration~\circled{2}. The
check fails when task success or task time degrades beyond a small limit. The \emph{discovered deadline}
\circled{3} of a pipeline is the time of its own work plus the largest injected pause that
passes the check (\S\ref{sec:design:profile}). The profiler pauses dependent
pipelines (pipelines where one consumes the output of another) jointly, because
their delays add up (\S\ref{sec:design:joint}).

Phoenix profiles each pipeline only \emph{once} per group of tasks, because
of our \emph{key observation}: an injected pause costs at least as much task
success as a co-running workload that causes the same delay
(\S\ref{sec:overview}). For example, under a CPU co-running workload that
causes a delay of \coruCpuDelay\,ms, a VLA pipeline keeps a task success of
\coruCpuSucc\%, compared with \coruInjAtCpu\% under injected pauses. Thus, a
discovered deadline holds under co-running workloads, and Phoenix does not
repeat discovery for each combination of co-running workloads~\cite{mars2011bubbleup,delimitrou2013arq,delimitrou2013paragon,delimitrou2014quasar}.

Deadline discovery is practical for three reasons. First, it is
\emph{automatic}: the developer provides only the processes of each pipeline,
its frame rate, and a command that runs one task and reports whether the task
succeeds and how long it takes. Second, it runs in a Physical AI
simulator~\cite{liu2023libero,koenig2004gazebo,todorov2012mujoco,nvidia2025isaacsim},
so every task that fails during discovery fails in simulation, and no real
robot, object, or person is at risk. Third, it is short: discovery
takes 2--5 hours for one group of tasks in LIBERO~\cite{liu2023libero} (a simulation
benchmark with four groups of manipulation tasks) and about 3.6 hours for the Nav2
navigation stack~\cite{macenski2020nav2}, on one GPU (\S\ref{sec:overview},
\S\ref{sec:design}).

\newpage
\textbf{Key idea 2: Replace priority with per-pipeline slack.} Online, a
\emph{deadline manager} \circled{4} orders pipelines by \emph{slack}, not by
fixed priorities. The slack of a pipeline is the time to its deadline minus its
remaining work. Phoenix computes slack per stage, against one
\emph{sub-deadline} per stage (the time by which the stage must finish). Unlike a fixed priority,
slack changes at run time: the pipeline that is closest to missing its deadline
runs first, and a pipeline with enough slack waits. The deadline manager acts
on slack through three mechanisms. First, the CPU scheduler \circled{5} runs pipeline threads ahead of
best-effort threads and prioritizes the pipeline thread with the least slack,
in every CPU stage before and after model inference (\S\ref{sec:design:cpu}).
Second, the GPU scheduler \circled{6} lets best-effort \emph{GPU kernels}
(functions that a CPU thread launches on the GPU) share the
GPU with a GPU request of a pipeline, and defers them when the request lacks
slack (\S\ref{sec:design:gpu}). Third, a memory throttler \circled{7}
throttles memory-intensive best-effort threads while a pipeline has low slack
(\S\ref{sec:design:mem}).

\textbf{Novelty.} Prior schedulers for deadline-based pipelines
(UrgenGo~\cite{zhu2025urgengo}, PAAM~\cite{enright2024paam}, and
GCAPS~\cite{wang2024gcaps}) take manually set deadlines or fixed priorities
from the developer, and they depend on one framework (e.g., ROS~2~\cite{macenski2022ros2}) or on a modified GPU driver.
Phoenix differs in three ways. First, Phoenix discovers each deadline from
task success and coordinates CPU/GPU scheduling and memory throttling.
Second,
Phoenix requires \emph{no} changes to the operating system kernel, the GPU
driver, or the robotics framework. The only change to the code of a pipeline
marks its GPU requests and publishes their deadlines (\S\ref{sec:overview}).
Third, the two key ideas are general. \chg{\mbox{Neither} key idea depends on where the
heterogeneous CPU-GPU system is: deadline discovery runs in a simulator, and the deadline
manager uses only per-pipeline slack.} Deadline discovery does not depend on the
online scheduler of Phoenix: in our evaluation, UrgenGo protects every
pipeline with the deadlines that Phoenix discovers (\S\ref{sec:eval:main}).
\chg{We apply deadline discovery to manipulation, localization, and
navigation pipelines.}

\textbf{Key results.} We evaluate Phoenix on a real edge server that runs
simulated robotic tasks, with a
VLA pipeline and SLAM pipelines next to best-effort workloads
(\S\ref{sec:method}). We compare Phoenix with two fixed priority orders
(\emph{VLA priority} and \emph{SLAM priority}, named after the pipeline with
the highest priority), three other Linux CPU schedulers,
two GPU schedulers (LithOS~\cite{coppock2025lithos} and Orion~\cite{strati2024orion}),
and our port of UrgenGo, and report three key results.
First, Phoenix protects every pipeline without a fixed priority: it
reduces the SLAM frames that are late or dropped from \wcPiTopSlam\% (VLA
priority) to \wcPhxSlam\%, and it raises task success from \wcBothSucc\% (SLAM
priority) to \wcPhxSucc\%, which is \wcPhxGapPiTop\ percentage points higher than VLA priority
(\S\ref{sec:eval:success}). With the same manually set deadlines, UrgenGo
reaches similar values (\wcUrgSlam\% and \wcUrgSucc\%). Second, discovered deadlines replace
manually set deadlines. A discovered deadline reaches the same task success as
a manually set deadline (89.8\% vs.\ 89.7\%, \S\ref{sec:eval:learned:libero}).
Third, Phoenix gives the slack of a pipeline to
best-effort workloads: the LLM task planner reaches 18\% more throughput than
under UrgenGo, at a similar task success (\wcPhxSucc\% vs.\ \wcUrgSucc\%,
\S\ref{sec:eval:success}). Protecting every pipeline has a cost: memory
throttling reduces the throughput of a memory-intensive vector search by 84\%
compared with VLA priority (\S\ref{sec:eval:be}).

We make the following key contributions:
\begin{itemize}
  \item We identify two key challenges in protecting every deadline-based
    pipeline on \chg{a heterogeneous CPU-GPU system (a system whose CPUs, GPUs, and memory
    serve several co-running workloads)}. First, the deadline of a pipeline depends
    on the robot, the task, and the scene and is hard to infer, yet
    state-of-the-art deadline-aware schedulers require the developer to set it
    manually. Second, enforcing a deadline requires
    coordination, yet CPU and GPU schedulers work independently and rely on
    fixed priorities (\S\ref{sec:motivation}).
  \item We propose Phoenix, to our knowledge the \emph{first} cooperative
    CPU-GPU scheduler that automatically discovers deadlines offline and
    enforces them online. Phoenix requires \emph{no} changes to the operating
    system kernel, the GPU driver, or the robotics framework
    (\S\ref{sec:overview}).
  \item We introduce \emph{automatic deadline discovery}. Phoenix pauses the
    processes of each pipeline in simulation and finds the largest injected
    pause that preserves task success. It profiles each pipeline only
    \emph{once}, and other deadline-aware schedulers can use the discovered
    deadlines (\S\ref{sec:design:profile}, \S\ref{sec:design:joint}).
  \item We replace priority with per-pipeline \emph{slack}. A deadline manager
    uses this slack to prioritize pipeline threads on the CPU, throttle
    memory-intensive best-effort threads, and defer best-effort GPU kernels
    (\S\ref{sec:design:cpu}, \S\ref{sec:design:mem}, \S\ref{sec:design:gpu}).
  \item \chg{Without loss of generality, we evaluate Phoenix on a real edge server
    (an on-premise server with CPUs and GPUs)} that runs simulated robotic
    tasks. Phoenix reduces late or dropped SLAM frames from \wcPiTopSlam\%
    (fixed VLA priority) to \wcPhxSlam\%, and raises task success from
    \wcBothSucc\% (fixed SLAM priority) to \wcPhxSucc\%. Discovered deadlines lead to the same
    task success as manually set ones (\S\ref{sec:eval}).
  \item We will open-source Phoenix and our delay-injection harness upon
    publication.
\end{itemize}

%% file: figures/intro_overview.tex
\begin{tikzpicture}[
    x=1cm, y=1cm,
    font=\fontfamily{phv}\fontsize{6.4}{7.4}\selectfont,
    >={Stealth[length=3.4pt, width=2.8pt]},
    card/.style={rounded corners=3.5pt, line width=0.75pt},
    box/.style={rounded corners=2.2pt, line width=0.55pt},
    pill/.style={rounded corners=2pt, align=center, inner sep=2.2pt},
    chip/.style={rounded corners=1.8pt, draw=black!55, line width=0.5pt,
                 align=center, inner sep=1.8pt, text=black!90,
                 minimum width=1.10cm, minimum height=0.38cm,
                 text height=4.3pt, text depth=1.1pt,
                 font=\fontfamily{phv}\fontsize{6.2}{7.0}\selectfont\bfseries},
    stage/.style={rounded corners=1.2pt, draw=black!40, line width=0.35pt,
                  inner sep=1.4pt, minimum width=0.50cm,
                  font=\fontfamily{phv}\fontsize{5.3}{5.9}\selectfont},
    title/.style={font=\fontfamily{phv}\fontsize{7.4}{8.4}\selectfont\bfseries},
    note/.style={font=\fontfamily{phv}\fontshape{sl}\fontsize{5.6}{6.4}\selectfont},
    flow/.style={->, line width=0.75pt, black!75},
  ]
  \definecolor{pfill}{RGB}{248,203,173}  \definecolor{ptext}{RGB}{132,60,12}
  \definecolor{preg}{RGB}{253,244,237}   \definecolor{pdraw}{RGB}{201,132,91}
  \definecolor{bfill}{RGB}{186,205,235}  \definecolor{btext}{RGB}{28,53,94}
  \definecolor{breg}{RGB}{236,241,249}   \definecolor{bdraw}{RGB}{72,94,126}
  \definecolor{nfill}{RGB}{46,60,79}
  \definecolor{rfill}{RGB}{251,222,219}  \definecolor{rdraw}{RGB}{210,78,78}
  \definecolor{rtext}{RGB}{178,24,24}
  \definecolor{gfill}{RGB}{232,234,237}  \definecolor{gdraw}{RGB}{130,138,148}
  \definecolor{cpucol}{RGB}{214,234,214}
  \definecolor{memcol}{RGB}{217,228,241}
  \definecolor{gpucol}{RGB}{252,236,186}
  \definecolor{okgreen}{RGB}{34,139,34}

  \draw[card, fill=preg, draw=pdraw] (0.00,4.30) rectangle (8.35,6.62);
  \node[title, text=ptext, anchor=west] at (0.20,6.35)
       {1. Offline: Automatic Deadline Discovery};
  \node[note, text=ptext!85, anchor=east] at (8.15,6.35) {Once per Group of Tasks};

  \draw[box, fill=white, draw=pdraw!80] (0.20,4.50) rectangle (2.40,6.08);
  \fill[bdraw!85, rounded corners=0.6pt] (0.50,5.24) rectangle (1.10,5.34);
  \draw[line width=1.7pt, bdraw, line cap=round, line join=round]
       (0.80,5.34) -- (0.62,5.64) -- (0.98,5.82);
  \draw[line width=0.9pt, bdraw, line cap=round]
       (0.98,5.82) -- (1.12,5.89) (0.98,5.82) -- (1.12,5.75);
  \fill[pdraw] (0.80,5.34) circle (1.6pt) (0.62,5.64) circle (1.6pt) (0.98,5.82) circle (1.4pt);
  \fill[okgreen!75] (1.26,5.31) circle (2.0pt);
  \node[align=center, text=btext,
        font=\fontfamily{phv}\fontsize{6.6}{7.6}\selectfont\bfseries]
       at (1.82,5.58) {Robot\\Task};
  \node[stage, fill=cpucol] (st1) at (0.58,4.92) {Sense};
  \node[stage, fill=gpucol] (st2) at (1.30,4.92) {Infer};
  \node[stage, fill=cpucol] (st3) at (2.02,4.92) {Act};
  \draw[->, line width=0.45pt, black!65] (st1) -- (st2);
  \draw[->, line width=0.45pt, black!65] (st2) -- (st3);
  \node[note, text=black!60, font=\fontfamily{phv}\fontshape{sl}\fontsize{5.2}{5.8}\selectfont]
       at (1.30,4.65) {Pipeline};

  \draw[box, fill=rfill, draw=rdraw, line width=0.65pt] (2.92,4.50) rectangle (5.12,6.08);
  \fill[rdraw] (3.22,5.80) circle (4.4pt);
  \fill[white] (3.174,5.736) rectangle (3.207,5.864);
  \fill[white] (3.233,5.736) rectangle (3.266,5.864);
  \node[text=rtext, anchor=west,
        font=\fontfamily{phv}\fontsize{6.2}{7.0}\selectfont\bfseries]
       at (3.42,5.80) {Inject Pauses};
  \node[align=center, text=rtext!85!black,
        font=\fontfamily{phv}\fontsize{5.8}{6.6}\selectfont]
       at (4.02,5.32) {Pause a pipeline\\in simulation};
  \fill[bdraw!80, rounded corners=0.8pt] (3.16,4.70) rectangle (3.74,4.88);
  \fill[rdraw!45]                        (3.74,4.70) rectangle (4.30,4.88);
  \fill[bdraw!80, rounded corners=0.8pt] (4.30,4.70) rectangle (4.88,4.88);
  \node[text=rtext, font=\fontfamily{phv}\fontsize{5.6}{6.0}\selectfont\bfseries]
       at (4.02,4.79) {$d$};

  \draw[box, fill=white, draw=pdraw!80] (5.64,4.50) rectangle (8.15,6.08);
  \node[text=ptext, font=\fontfamily{phv}\fontsize{5.5}{6.3}\selectfont\bfseries]
       at (6.895,5.92) {Task Success vs.\ Delay};
  \fill[okgreen!9] (6.04,4.82) rectangle (7.00,5.72);
  \fill[rfill!55]  (7.00,4.82) rectangle (7.96,5.72);
  \draw[->, line width=0.5pt, black!70] (6.04,4.82) -- (8.02,4.82);
  \draw[->, line width=0.5pt, black!70] (6.04,4.82) -- (6.04,5.76);
  \node[rotate=90, text=black!75, font=\fontfamily{phv}\fontsize{4.9}{5.3}\selectfont]
       at (5.87,5.27) {Task Success};
  \node[text=black!75, font=\fontfamily{phv}\fontsize{5.1}{5.5}\selectfont]
       at (7.00,4.65) {Injected Pause $d$};
  \draw[densely dashed, line width=0.5pt, okgreen!80!black] (6.04,5.42) -- (7.96,5.42);
  \node[note, text=okgreen!75!black, anchor=north west, inner sep=1pt,
        font=\fontfamily{phv}\fontshape{sl}\fontsize{4.9}{5.3}\selectfont]
       at (6.08,5.40) {Check Limit};
  \draw[line width=1.05pt, bdraw, line join=round, line cap=round]
       (6.08,5.58) -- (6.52,5.57) -- (7.00,5.48) -- (7.50,5.15) -- (7.94,4.92);
  \draw[densely dotted, line width=0.55pt, rtext] (7.00,5.48) -- (7.00,4.82);
  \fill[rtext] (7.00,5.48) circle (1.7pt);
  \draw[rtext, line width=0.6pt] (7.00,5.48) circle (3.3pt);
  \node[text=rtext, anchor=east, font=\fontfamily{phv}\fontsize{5.6}{6.0}\selectfont\bfseries]
       at (6.97,4.98) {$d^*$};

  \draw[flow] (2.40,5.29) -- (2.92,5.29);
  \draw[flow] (5.12,5.29) -- (5.64,5.29);

  \draw[->, line width=1.25pt, rtext] (4.175,4.30) -- (4.175,3.44);
  \node[pill, fill=rfill, draw=rdraw, line width=0.55pt, text=rtext,
        font=\fontfamily{phv}\fontsize{6.4}{7.2}\selectfont\bfseries,
        inner xsep=6pt, inner ysep=1.8pt]
        at (4.175,3.88) {Discovered Deadlines};

  \draw[card, fill=breg, draw=bdraw] (0.00,0.10) rectangle (8.35,3.44);
  \node[title, text=btext, anchor=west] at (0.20,3.17)
       {2. Online: Slack-Driven Cooperative Scheduling};
  \node[note, text=btext!85, anchor=east] at (8.15,3.17) {\chg{CPU-GPU System}};

  \draw[rounded corners=2.5pt, fill=nfill, draw=nfill] (0.20,2.52) rectangle (8.15,2.96);
  \node[text=white, anchor=west,
        font=\fontfamily{phv}\fontsize{6.8}{7.6}\selectfont\bfseries]
        at (0.32,2.74) {Deadline Manager};
  \node[text=white!85!nfill, anchor=east,
        font=\fontfamily{phv}\fontshape{sl}\fontsize{5.5}{6.1}\selectfont]
        at (8.03,2.74) {Slack = Time to Deadline $-$ Remaining Work};

  \tikzset{mech/.style={rounded corners=1.8pt, draw=black!55, line width=0.5pt, align=center,
                        inner sep=1.5pt, minimum height=0.50cm, text=black!90,
                        font=\fontfamily{phv}\fontsize{5.8}{6.3}\selectfont}}
  \node[mech, fill=cpucol, minimum width=2.20cm] (cpus) at (1.30,2.02)
       {\textbf{CPU Scheduler}\\[-0.6pt]\fontshape{sl}\fontsize{5.0}{5.4}\selectfont Least slack first};
  \node[mech, fill=gpucol, minimum width=2.30cm] (gpus) at (4.30,2.02)
       {\textbf{GPU Scheduler}\\[-0.6pt]\fontshape{sl}\fontsize{5.0}{5.4}\selectfont Defers best-effort kernels};
  \node[mech, fill=memcol, minimum width=2.50cm] (mems) at (6.90,2.02)
       {\textbf{Memory Throttler}\\[-0.6pt]\fontshape{sl}\fontsize{5.0}{5.4}\selectfont Throttles best-effort threads};
  \foreach \n in {cpus, gpus, mems}
    \draw[flow, bdraw] (\n.north |- 0,2.52) -- (\n.north);
  \draw[<->, line width=0.75pt, bdraw] (cpus.east) -- (gpus.west);
  \node[text=btext, inner sep=0pt,
        font=\fontfamily{phv}\fontshape{sl}\fontsize{4.9}{5.3}\selectfont]
        at ($(cpus.east)!0.5!(gpus.west)+(-0.02,-0.11)$) {Cooperate};

  \draw[box, fill=white, draw=bdraw!55, line width=0.5pt] (0.20,0.28) rectangle (8.15,1.58);
  \tikzset{blk/.style={font=\fontfamily{phv}\fontsize{5.4}{6.0}\selectfont\bfseries},
           ann/.style={font=\fontfamily{phv}\fontshape{sl}\fontsize{4.9}{5.3}\selectfont, text=black!70}}
  \fill[bdraw]            (0.95,0.80) rectangle (2.10,1.06);
  \fill[gfill]            (2.10,0.80) rectangle (3.90,1.06);
  \fill[bfill]            (3.90,0.80) rectangle (5.20,1.06);
  \draw[gdraw, line width=0.35pt] (2.10,0.80) rectangle (3.90,1.06);
  \node[blk, text=white]    at (1.525,0.93) {Pipeline A};
  \node[blk, text=black!70] at (3.00,0.93)  {Best-Effort};
  \node[blk, text=btext]    at (4.55,0.93)  {Pipeline B};
  \draw[->, line width=0.5pt, black!70] (0.80,0.80) -- (5.80,0.80);
  \node[ann, anchor=west] at (0.30,0.93) {CPU,};
  \node[ann, anchor=west] at (0.30,0.74) {GPU};
  \node[ann, anchor=north east] at (5.82,0.77) {Time};
  \foreach \x/\l/\yb in {2.40/A/1.06, 5.45/B/0.80} {
    \draw[line width=0.8pt, rtext] (\x,\yb) -- (\x,1.28);
    \fill[rtext] (\x,\yb) -- ++(-0.045,0.07) -- ++(0.09,0) -- cycle;
    \node[text=rtext, font=\fontfamily{phv}\fontsize{5.0}{5.4}\selectfont\bfseries]
         at (\x,1.38) {Deadline \l};
  }
  \node[ann] at (1.525,0.62) {Least slack: first};
  \node[ann] at (3.00,0.62)  {Runs in the slack of B};
  \node[ann] at (4.55,0.62)  {On time};
  \foreach \cy/\t in {1.20/{Every pipeline\\is protected}, 0.66/{Best-effort\\uses slack}} {
    \fill[okgreen!80!black] (6.28,\cy) circle (3.2pt);
    \draw[white, line width=0.7pt, line cap=round, line join=round]
         ($(6.28,\cy)+(-1.6pt,0.1pt)$) -- ($(6.28,\cy)+(-0.4pt,-1.2pt)$) -- ($(6.28,\cy)+(1.7pt,1.4pt)$);
    \node[text=black!85, anchor=west, align=left,
          font=\fontfamily{phv}\fontsize{5.4}{6.0}\selectfont\bfseries] at (6.46,\cy) {\t};
  }
  \tikzset{stepn/.style={circle, fill=black, draw=white, line width=0.4pt, text=white, inner sep=0pt,
                         minimum size=7.2pt,
                         font=\fontfamily{phv}\fontsize{5.4}{5.4}\selectfont\bfseries}}
  \node[stepn] at (2.92,6.08) {1};
  \node[stepn] at (5.64,6.08) {2};
  \node[stepn] at (2.86,3.88) {3};
  \node[stepn] at (0.20,2.96) {4};
  \node[stepn] at (cpus.north west) {5};
  \node[stepn] at (gpus.north west) {6};
  \node[stepn] at (mems.north west) {7};
\end{tikzpicture}

%% file: sections/motivation.tex
\section{Background and Motivation}
\label{sec:motivation}

This section describes Physical AI pipelines (\S\ref{sec:mot:pipelines}) and
the two key challenges in protecting every pipeline (\S\ref{sec:mot:learn},
\S\ref{sec:mot:schedulers}).

\subsection{Physical AI Pipelines}
\label{sec:mot:pipelines}

A Physical AI system executes \emph{deadline-based pipelines} (sensing,
inference, actuation)~\cite{zhu2025urgengo,foukas2021concordia}. A
deadline-based pipeline is a sequence of dependent stages that an input
triggers. We call one input of a pipeline a \emph{frame} (e.g., one camera
image), and the result of its last stage an \emph{output} (e.g., one action
of a robot). The \emph{end-to-end time} of an output is the time from the
arrival of its frame to the output. The \emph{end-to-end deadline} (in
short, the \emph{deadline}) of a pipeline bounds the end-to-end time of each of
its outputs. The deadline is \emph{soft}: one late output does not make a robot
fail. Instead, the more outputs miss the deadline, the lower the \emph{task
success} of the robot (the fraction of \emph{episodes}, i.e., attempts at a
task, that the robot completes) (\S\ref{sec:mot:learn}). A scheduler \emph{protects} a pipeline if the
outputs of the pipeline meet its deadline.

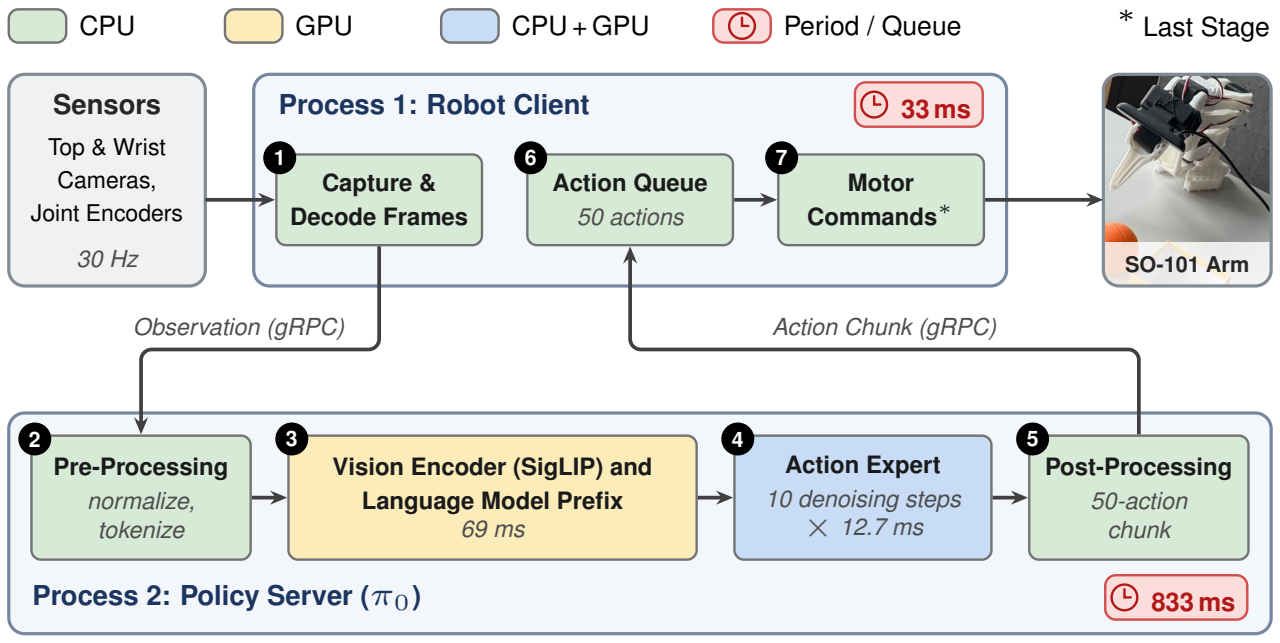
\begin{figure}[!h]
  \centering
  \input{figures/pi0_pipeline.tex}
  \caption{The $\pi_0$ pipeline: seven stages in two processes.}
  \label{fig:mot:pi0}
\end{figure}

Our running example is a vision-language-action (VLA) model, a robot foundation
model~\cite{brohan2023rt2,octo2024,kim2024openvla,black2024pi0,black2025pi05}
that serves as the \emph{policy} of a robot (the model that computes its
actions). A VLA model maps camera images and a language instruction to an
\emph{action chunk} (a sequence of robot actions). Figure~\ref{fig:mot:pi0}
shows the pipeline of the VLA model $\pi_0$~\cite{black2024pi0} under
LeRobot~\cite{cadene2024lerobot}, a robot-learning library. The pipeline has
seven stages (\circled{1}--\circled{7}) in two processes, the \emph{robot
client} and the \emph{policy server}. We call
the four stages of the policy server (\circled{2}--\circled{5}) one \emph{model
call}, and its execution time the \emph{chunk time}. The end-to-end time of a
chunk is the chunk time plus the time of the CPU stages before and after the
model call. Our experiments use $\pi_{0.5}$~\cite{black2025pi05}, the successor
of $\pi_0$ with the same stages. A model call of $\pi_{0.5}$ takes
\motAloneMs\,ms when $\pi_{0.5}$ runs alone on our edge server.

\chg{A \emph{heterogeneous CPU-GPU system} (a system whose CPUs, GPUs, and memory
serve several co-running workloads) multiplexes}
several such pipelines with \emph{best-effort workloads} (workloads without a
deadline). \chg{Such a system can be on a robot, on an \emph{edge server} (an
on-premise server with CPUs and GPUs), or in the cloud.} Three properties of a deadline-based
pipeline make scheduling difficult. First, a pipeline spans multiple processes,
whereas the operating system schedules individual
threads~\cite{linux2026sched7}, and a GPU scheduler schedules individual
\emph{GPU kernels} (functions that a CPU thread launches on the
GPU)~\cite{han2022reef,strati2024orion}. Second, a pipeline uses the CPU and
the GPU at the same time: in each of the 10 \emph{denoising steps} of stage
\circled{4} (the steps in which the model refines the action chunk), the CPU is busy for 12.6 of the 12.7\,ms and the GPU for
10.0\,ms. Thus, a delay on either resource delays the model call. Third,
pipelines can depend on each other.

\subsection[Challenge 1: The Deadline of a Pipeline Depends on the Task]{Challenge 1: The Deadline of a Pipeline\\ Depends on the Task}
\label{sec:mot:learn}

Existing deadline-aware schedulers (\texttt{SCHED\_DEADLINE}~\cite{linux2026scheddeadline},
UrgenGo~\cite{zhu2025urgengo}, ROS-Llama~\cite{blass2021rosllama}, and
D3~\cite{gog2022d3}) request the deadline from the developer. We show that
such a value is difficult to set correctly, for two reasons.

\noindent\textbf{Reason 1: The deadline depends on the robot, the task, and the
scene.} We measure the
deadline of a pipeline as the largest end-to-end time at which its task success
stays close to its task success with no delay (\S\ref{sec:design:profile}).
We measure it in simulation for eight \emph{settings}
(Figure~\ref{fig:mot-deadlines-matter}). A setting is one robot with its policy
and its task or group of tasks. The eight settings are $\pi_{0.5}$ in the LIBERO
simulator~\cite{liu2023libero} with two \emph{groups of tasks} (LIBERO-Spatial
and LIBERO-10) and with one LIBERO-Spatial task in which either the object or
the goal moves at 5\,cm/s~\cite{wen2026vlalagbench}, a bimanual ALOHA
arm~\cite{zhao2023aloha}, a mobile
manipulator~\cite{nasiriany2026robocasa365,guo2026xiaomirobotics1}, a WidowX
arm~\cite{li2024simpler,zheng2026xvla}, and a TurtleBot3 mobile robot with the
Nav2 navigation stack~\cite{macenski2020nav2}.
To this end, we build a \emph{delay-injection harness} that injects delays into
a pipeline in simulation, with the same method as the offline profiler of Phoenix
(\S\ref{sec:design:profile}). For each setting, the harness sets the end-to-end
time of \emph{every} output to a fixed value, and the robot executes the action
chunk that it already has until the next one arrives.
We run the same 100 to 360 episodes for
each value (30 or 90 for navigation).

\input{figures/mot_deadlines_matter}

Figure~\ref{fig:mot-deadlines-matter}a shows one episode per setting with every
output on time (left) and late (right). Figure~\ref{fig:mot-deadlines-matter}b
shows the task success of each setting \emph{relative} to its task success with
no delay; the dashed line marks the deadline. We make four key observations. First, in every setting, task success drops when the end-to-end
time exceeds the deadline. For example, LIBERO-Spatial retains only 42\% of its task success
at twice its deadline of 300\,ms. Second, the deadline differs by 32$\times$
across the eight settings, from 50\,ms (moving goal) to 1.6\,s (WidowX). Third,
the scene alone changes the deadline. With the same policy, the deadline is
300\,ms in the static scenes of LIBERO-Spatial, 100\,ms when the object of one
of its tasks moves, and 50\,ms when the goal moves. The two moving settings
have a deadline shorter than one model call of $\pi_{0.5}$ on our edge server.
They require a more powerful GPU or a smaller model, so we do not evaluate them
in the rest of the paper. Fourth, task success drops with the \emph{share} of
late outputs (Figure~\ref{fig:mot:miss-share}). When 10\%, 50\%, and 100\% of
the outputs of LIBERO-Spatial take 650\,ms instead of 250\,ms, task success
drops by 4, 15, and 64 percentage points. With a moving object (650\,ms instead
of 100\,ms), it drops by 9, 40, and 83 percentage points.

\input{figures/mot_miss_share}

\noindent\textbf{Reason 2: The deadlines of dependent pipelines depend on each
other.} Nav2 has three \emph{dependent} pipelines: a path planner (1\,Hz), a
controller (30\,Hz) that follows the path of the path planner, and a control
loop (100\,Hz). We allow a delay to lengthen the median \emph{task time} (the
time that the robot needs for its task) by at most 10\%. For each pipeline
alone, we find the largest delay within this limit. With the three delays at
the same time, the median task time grows by 10.8\%, which exceeds the limit
(\S\ref{sec:design:joint}). Thus, a developer must set the deadlines of
dependent pipelines together.

We conclude that a system must measure the deadline of a pipeline from task
success, for each group of tasks and each scene, and jointly for dependent
pipelines. Setting the deadline by hand requires the same measurement. When the
scene changes, the system must measure the deadline again;
runtime monitors for robot policies can detect such a
change~\cite{agia2024sentinel,xu2025faildetect,romer2025fiper}. No existing
deadline-aware scheduler performs this measurement.

\subsection[Challenge 2: Enforcing a Deadline Requires Coordination]{Challenge 2: Enforcing a Deadline\\ Requires Coordination}
\label{sec:mot:schedulers}

Co-running workloads increase the end-to-end time of a pipeline beyond its
deadline. For example, we measure the end-to-end times of $\pi_{0.5}$ when it
shares a machine without a GPU scheduler with a large language model (LLM), a
vision model, and CPU jobs. With these times in the simulator, task success
drops from 98\% to 65\% in LIBERO-Spatial
(Figure~\ref{fig:mot-deadlines-matter}c). We show on our edge server that general-purpose
CPU and GPU schedulers do not protect every pipeline, even when the developer
knows the deadline and configures the schedulers for it.

\noindent\textbf{Setup.} We run two pipelines on our edge server (8 CPU cores
and one GPU, \S\ref{sec:method}). The VLA pipeline, $\pi_{0.5}$, runs
LIBERO-Spatial tasks with a deadline of 300\,ms. The simultaneous localization and mapping (SLAM) pipeline,
ORB-SLAM3~\cite{campos2021orbslam3}, receives one camera frame every 33\,ms. A
frame of ORB-SLAM3 is \emph{late or dropped} if ORB-SLAM3 drops it or finishes
it more than 33\,ms after it arrives. The two pipelines share the CPU with a
best-effort \emph{job mix} (vector search, video encoding, and compression),
and $\pi_{0.5}$ shares the GPU with a best-effort LLM task planner. The
pipelines and the job mix keep about 7 of the 8 CPU
cores busy.

\emph{Study~1} compares six pairs of one CPU scheduler and one GPU scheduler
(Figure~\ref{fig:mot:pairs}a,b). On the CPU, \fifoPi, which we call \emph{VLA
priority}, runs every thread of $\pi_{0.5}$ at a Linux real-time priority above
every other thread, whereas EEVDF (the Linux default),
\texttt{scx\_lavd}~\cite{min2026lavd}, and
\texttt{SCHED\_DEADLINE}~\cite{linux2026scheddeadline} do not. On the GPU, \emph{default sharing} uses no GPU scheduler, whereas
REEF-lite (our simplified version of REEF~\cite{han2022reef}) and
Orion~\cite{strati2024orion} defer the best-effort GPU kernels during a model
call of $\pi_{0.5}$ (Orion only when they use the same GPU resources). \emph{Study~2}
compares the two possible fixed priority orders (Figure~\ref{fig:mot:pairs}c):
VLA priority, and \fifoSlamPi, which we call \emph{SLAM priority}. Study~2 uses
REEF-lite and two ORB-SLAM3 instances, and its simulated arm moves in real time
(\emph{wall-clock control}), so a late action chunk reaches an arm that has
moved.

\input{figures/mot_pairs}

We make three key observations from Figure~\ref{fig:mot:pairs}.

\noindent\textbf{Observation 1: The CPU scheduler and the GPU scheduler must
cooperate.} A model call uses both resources, so both schedulers must favor the
\emph{same} pipeline (Figure~\ref{fig:mot:pairs}b). When only the CPU scheduler
favors $\pi_{0.5}$ (VLA priority with default sharing), the median chunk time
is 648\,ms, and $\pi_{0.5}$ misses its deadline in \motDefShareMiss\% of the
chunks. When only the GPU scheduler favors $\pi_{0.5}$ (EEVDF with REEF-lite),
the median chunk time is 250\,ms, and 4.4\% of the chunks miss the deadline.
Only when both schedulers favor $\pi_{0.5}$ (VLA priority with REEF-lite) does
the median chunk time drop to \emPiTopMedian\,ms. Even then, a model call takes
12\,ms longer than alone, because neither scheduler manages the memory: a
best-effort thread on \emph{another} CPU core competes for shared caches.

\noindent\textbf{Observation 2: A fixed priority protects one pipeline at the
expense of the other.} VLA priority reaches a task success of \wcPiTopSucc\%,
but \wcPiTopSlam\% of the ORB-SLAM3 frames are late or dropped
(Figure~\ref{fig:mot:pairs}c). SLAM priority leaves only \wcBothSlam\% of the
ORB-SLAM3 frames late or dropped, but task success drops to \wcBothSucc\%. The
reason is that the CPU stages of $\pi_{0.5}$ before and after the model call
wait for ORB-SLAM3: their median time grows from 8\,ms to 145--214\,ms.
The server is not overloaded: on the same workload, Phoenix reaches a task
success of \wcPhxSucc\% with \wcPhxSlam\% of the ORB-SLAM3 frames late or
dropped (\S\ref{sec:eval:success}).

\noindent\textbf{Observation 3: The schedulers do not use the slack of a
pipeline.} The \emph{slack} of a pipeline is the time to its deadline minus its
remaining work. With VLA priority and REEF-lite, about 90\,ms of the 300\,ms deadline of
$\pi_{0.5}$ remain after the model call. Yet REEF-lite defers the best-effort
GPU kernels during \emph{every} model call. As a result, the LLM task planner
reaches only 59\% of the throughput that it reaches alone, compared with 70\%
under default sharing (Figure~\ref{fig:mot:pairs}a).

We conclude that enforcing a deadline requires coordination across the CPU, the
GPU, and the memory (Observation~1), and across pipelines
(Observations~2 and~3). One prior scheduler, UrgenGo, schedules the CPU and
the GPU by deadline without a fixed priority, but it requires a manually set
deadline for each pipeline (\S\ref{sec:mot:learn}, \S\ref{sec:eval}).

\noindent\textbf{Our goal} is to protect every deadline-based pipeline on a
\chg{heterogeneous CPU-GPU system without} manually set deadlines and without fixed priorities,
while efficiently serving best-effort workloads.

%% file: figures/pi0_pipeline.tex
\begin{tikzpicture}[
    x=1cm, y=1cm,
    font=\fontfamily{phv}\fontsize{6.0}{6.9}\selectfont,
    >={Stealth[length=3.2pt, width=2.6pt]},
    panel/.style={rounded corners=3pt, line width=0.6pt, draw=bdraw!75, fill=breg},
    stage/.style={rounded corners=1.8pt, draw=black!55, line width=0.45pt, align=center,
                  inner sep=1.2pt, text=black!90, minimum height=0.60cm},
    cpu/.style={stage, fill=cpucol},
    gpu/.style={stage, fill=gpucol},
    both/.style={stage, fill=bothcol},
    ptitle/.style={font=\fontfamily{phv}\fontsize{6.2}{7}\selectfont\bfseries, text=btext, inner sep=0pt},
    tm/.style={font=\fontfamily{phv}\fontshape{sl}\fontsize{5.3}{6}\selectfont, text=black!70},
    lbl/.style={font=\fontfamily{phv}\fontshape{sl}\fontsize{5.3}{6}\selectfont, text=black!70,
                fill=white, inner sep=1.3pt},
    badge/.style={rounded corners=2pt, draw=rdraw, fill=rfill, line width=0.45pt, text=rtext,
                  inner xsep=2.2pt, inner ysep=1.5pt,
                  font=\fontfamily{phv}\fontsize{5.8}{6.5}\selectfont\bfseries},
    flow/.style={->, line width=0.7pt, black!75, rounded corners=2pt},
  ]
  \def\tm#1{{\fontfamily{phv}\fontshape{sl}\fontsize{5.3}{6}\selectfont\color{black!70}#1}}
  \def\nm#1{{\fontfamily{phv}\fontseries{b}\fontsize{5.4}{6.2}\selectfont#1}}
  \definecolor{cpucol}{RGB}{214,234,214}
  \definecolor{gpucol}{RGB}{252,236,186}
  \definecolor{bothcol}{RGB}{200,220,245}
  \definecolor{btext}{RGB}{28,53,94}
  \definecolor{breg}{RGB}{243,246,251}   \definecolor{bdraw}{RGB}{72,94,126}
  \definecolor{rfill}{RGB}{251,222,219}  \definecolor{rdraw}{RGB}{210,78,78}
  \definecolor{rtext}{RGB}{178,24,24}
  \definecolor{gfill}{RGB}{240,241,243}  \definecolor{gdraw}{RGB}{130,138,148}
  \tikzset{pics/clock/.style={code={
      \draw[line width=0.45pt, rtext] (0,0) circle (0.085);
      \draw[line width=0.45pt, rtext, line cap=round] (0,0.055) -- (0,0) -- (0.042,0);}}}

  \begin{scope}[yshift=4.22cm]
    \node[cpu,  minimum height=0.22cm, minimum width=0.38cm] at (0.19,0) {};
    \node[anchor=west, inner sep=0pt] at (0.46,0) {CPU};
    \node[gpu,  minimum height=0.22cm, minimum width=0.38cm] at (1.62,0) {};
    \node[anchor=west, inner sep=0pt] at (1.89,0) {GPU};
    \node[both, minimum height=0.22cm, minimum width=0.38cm] at (3.05,0) {};
    \node[anchor=west, inner sep=0pt] at (3.32,0) {CPU\,+\,GPU};
    \node[badge, minimum width=0.38cm, minimum height=0.22cm, inner sep=0pt] at (4.85,0) {};
    \pic at (4.85,0) {clock};
    \node[anchor=west, inner sep=0pt] at (5.12,0) {Period / Queue};
    \node[anchor=east, inner sep=0pt] at (8.35,0) {$^{*}$\,Last Stage};
  \end{scope}

  \draw[rounded corners=3pt, line width=0.6pt, draw=gdraw, fill=gfill] (0.00,2.50) rectangle (1.30,3.90);
  \node[ptitle, text=black!85] at (0.65,3.70) {Sensors};
  \node[align=center, inner sep=0pt, font=\fontfamily{phv}\fontsize{5.2}{6.2}\selectfont] at (0.65,3.20)
       {Top \& Wrist\\Cameras,\\Joint Encoders};
  \node[tm] at (0.65,2.68) {30 Hz};

  \draw[panel] (1.62,2.50) rectangle (6.60,3.90);
  \node[ptitle, anchor=west] at (1.78,3.70) {Process 1: Robot Client};
  \node[cpu, minimum width=1.36cm] (cap)   at (2.45,3.07) {\nm{Capture \&}\\[-0.5pt]\nm{Decode Frames}};
  \node[cpu, minimum width=1.36cm] (queue) at (4.11,3.07) {\nm{Action Queue}\\[-0.5pt]\tm{50 actions}};
  \node[cpu, minimum width=1.36cm] (motor) at (5.77,3.07) {\nm{Motor}\\[-0.5pt]\nm{Commands$^{*}$}};
  \node[badge, anchor=east] (d33) at (6.45,3.70) {\phantom{\tikz\pic{clock};}\hspace{1.2pt}33\,ms};
  \pic at ($(d33.west)+(0.135,0)$) {clock};

  \begin{scope}
    \clip[rounded corners=3pt] (7.24,2.50) rectangle (8.35,3.90);
    \node[inner sep=0pt] at (7.795,3.20) {\includegraphics[height=1.46cm]{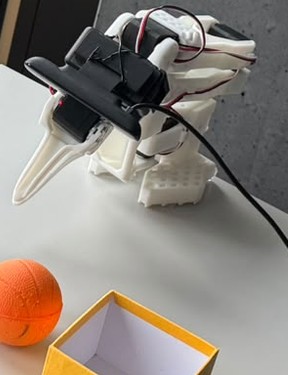}};
    \fill[white, opacity=0.82] (7.24,2.50) rectangle (8.35,2.79);
  \end{scope}
  \draw[rounded corners=3pt, line width=0.6pt, draw=gdraw] (7.24,2.50) rectangle (8.35,3.90);
  \node[inner sep=0pt, font=\fontfamily{phv}\fontsize{4.9}{5.6}\selectfont\bfseries, text=black!85]
       at (7.795,2.645) {SO-101 Arm};

  \draw[panel] (0.00,0.20) rectangle (8.35,1.66);
  \node[cpu,  minimum width=1.45cm, minimum height=0.82cm] (pre)  at (0.875,1.10)
       {\nm{Pre-Processing}\\[-0.5pt]\tm{normalize,}\\[-1.5pt]\tm{tokenize}};
  \node[gpu,  minimum width=2.70cm, minimum height=0.82cm] (vis)  at (3.20,1.10)
       {\nm{Vision Encoder (SigLIP) and}\\[-0.5pt]\nm{Language Model Prefix}\\[-1.5pt]\tm{69 ms}};
  \node[both, minimum width=1.70cm, minimum height=0.82cm] (act)  at (5.65,1.10)
       {\nm{Action Expert}\\[-0.5pt]\tm{10 denoising steps}\\[-1.5pt]\tm{$\times$ 12.7 ms}};
  \node[cpu,  minimum width=1.45cm, minimum height=0.82cm] (post) at (7.475,1.10)
       {\nm{Post-Processing}\\[-0.5pt]\tm{50-action}\\[-1.5pt]\tm{chunk}};
  \node[ptitle, anchor=west] at (0.15,0.44) {Process 2: Policy Server ($\pi_0$)};
  \node[badge, anchor=east] (d833) at (8.20,0.44) {\phantom{\tikz\pic{clock};}\hspace{1.2pt}833\,ms};
  \pic at ($(d833.west)+(0.135,0)$) {clock};

  \tikzset{stepn/.style={circle, fill=black, text=white, inner sep=0pt, minimum size=6.2pt,
                         font=\fontfamily{phv}\fontsize{4.8}{4.8}\selectfont\bfseries}}
  \foreach \n/\k in {cap/1, pre/2, vis/3, act/4, post/5, queue/6, motor/7}
    \node[stepn] at ($(\n.north west)+(0.03,-0.03)$) {\k};

  \draw[flow] (1.30,3.07) -- (cap.west);
  \draw[flow] (queue) -- (motor);
  \draw[flow] (motor.east) -- (7.24,3.07);
  \draw[flow] (pre) -- (vis);
  \draw[flow] (vis) -- (act);
  \draw[flow] (act) -- (post);
  \draw[flow] (cap.south) -- (2.45,2.08) -- (0.875,2.08) -- (pre.north);
  \node[lbl, fill=none, anchor=south, inner sep=1.6pt] at (1.52,2.08) {Observation (gRPC)};
  \draw[flow] (post.north) -- (7.475,2.08) -- (4.11,2.08) -- (queue.south);
  \node[lbl, fill=none, anchor=south, inner sep=1.6pt] at (5.79,2.08) {Action Chunk (gRPC)};
\end{tikzpicture}

%% file: figures/mot_deadlines_matter.tex
\begin{figure*}[t]
\centering
\definecolor{dmok}{RGB}{38,140,84}\definecolor{dmlate}{RGB}{196,52,46}\definecolor{dmgray}{RGB}{110,110,110}
\newcommand{\dmpair}[4]{%
  \parbox[c]{1.88cm}{\raggedright\scriptsize\textbf{#1}\\[-1.5pt]\textcolor{dmgray}{Late: #2}} &
  \raisebox{-0.5\height}{\fcolorbox{dmok}{white}{\includegraphics[width=3.25cm]{#3}}} &
  \raisebox{-0.5\height}{\fcolorbox{dmlate}{white}{\includegraphics[width=3.25cm]{#4}}}\\[7.6pt]}
\pgfplotsset{
  dm/.style={
    axis lines=left, axis line style={line width=0.4pt, black!60, -},
    tick label style={font=\scriptsize, text=black!85}, label style={font=\scriptsize},
    tick align=outside, major tick length=1.5pt, tick style={black!60, line width=0.3pt},
    minor tick style={draw=none},
    ymajorgrids, grid style={black!8, line width=0.3pt},
    title style={font=\scriptsize\bfseries, yshift=-3pt},
    xlabel style={yshift=3pt}, ylabel style={yshift=-4pt},
  },
  dmline/.style={line width=1.0pt, line cap=round, line join=round, mark=none},
  d-spatial/.style={dmline, color={rgb,255:red,33;green,102;blue,172}},
  d-libero10/.style={dmline, color={rgb,255:red,103;green,169;blue,207}},
  d-widowx/.style={dmline, color={rgb,255:red,27;green,158;blue,119}},
  d-aloha/.style={dmline, color={rgb,255:red,117;green,112;blue,179}},
  d-mobile/.style={dmline, color={rgb,255:red,128;green,128;blue,128}},
  d-nav/.style={dmline, color={rgb,255:red,230;green,159;blue,0}},
  d-movobj/.style={dmline, color={rgb,255:red,214;green,96;blue,77}, dash pattern=on 3pt off 1.5pt},
  d-movgoal/.style={dmline, color={rgb,255:red,165;green,15;blue,21}, dash pattern=on 3pt off 1.5pt},
}
\begin{tabular}{@{}c@{\hspace{0.22cm}}c@{}}
\begin{minipage}[c]{8.76cm}
  \setlength{\tabcolsep}{0pt}\setlength{\fboxsep}{0pt}\setlength{\fboxrule}{0.7pt}
  \begin{tabular}{@{}l@{\hspace{2pt}}c@{\hspace{3pt}}c@{}}
  \scriptsize\textbf{(a) Same Episode} &
  \scriptsize\textcolor{dmok}{\textbf{Outputs on Time}: Task Succeeds} &
  \scriptsize\textcolor{dmlate}{\textbf{Outputs Late}: Task Fails}\\[5pt]
  \dmpair{Moving Goal}{400\,ms}{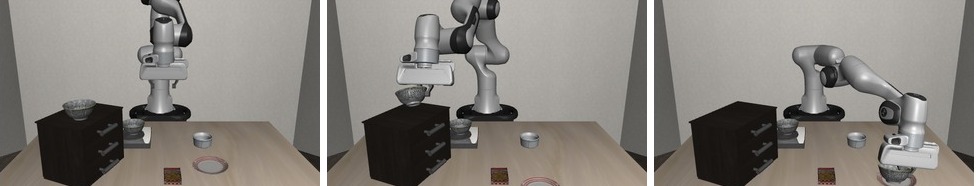}{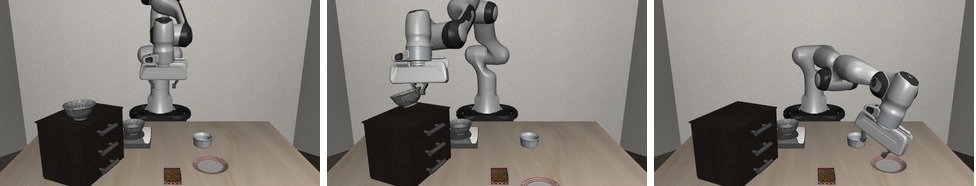}
  \dmpair{LIBERO-Spatial}{650\,ms}{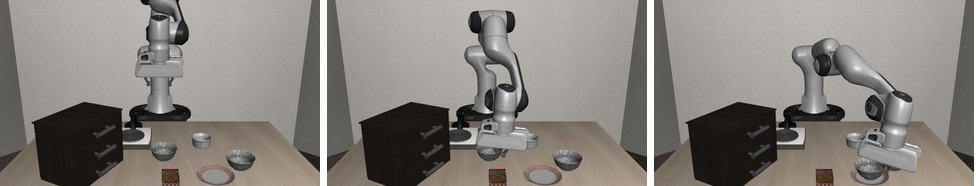}{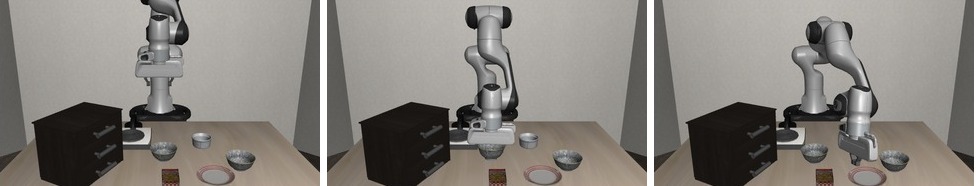}
  \dmpair{LIBERO-10}{650\,ms}{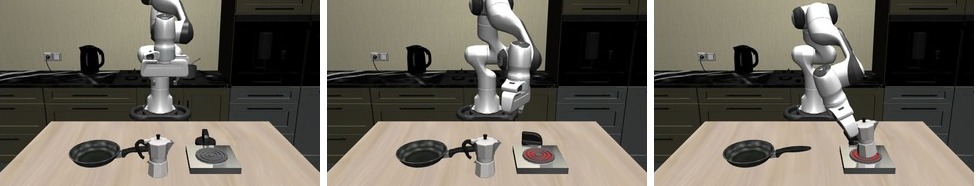}{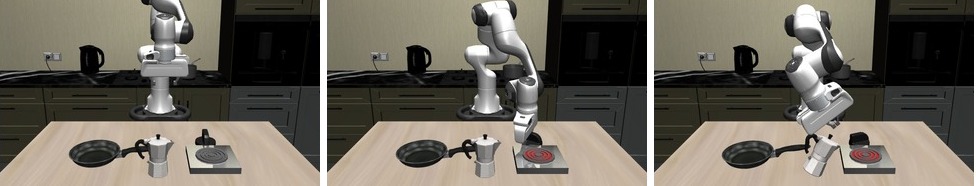}
  \dmpair{WidowX}{3200\,ms}{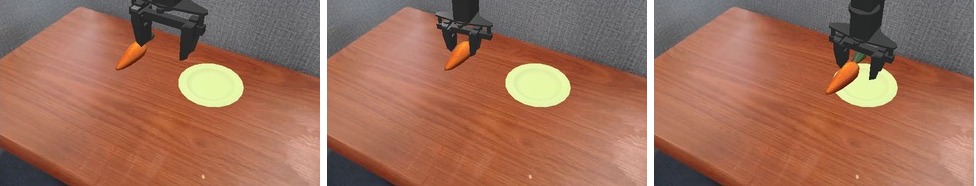}{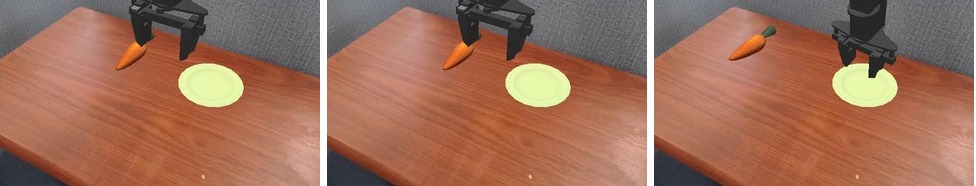}
  \dmpair{Mobile Manip.}{500\,ms}{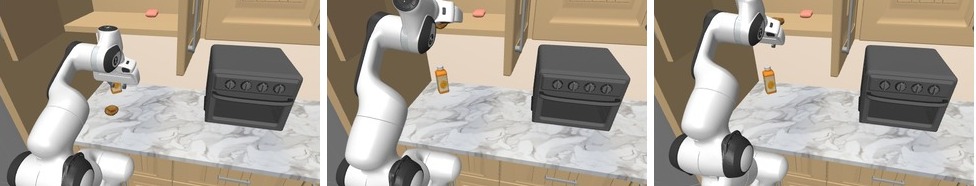}{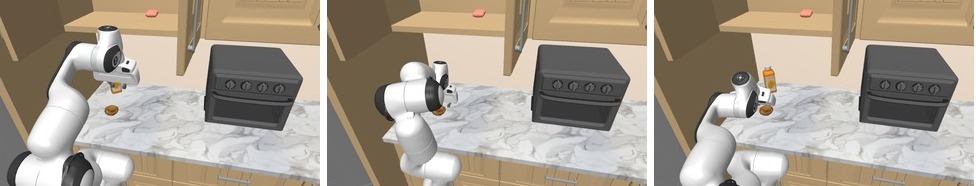}
  \dmpair{Navigation}{1200\,ms}{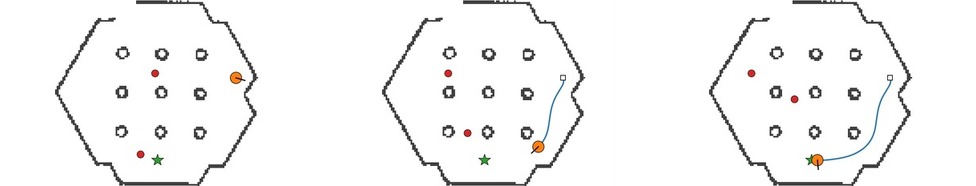}{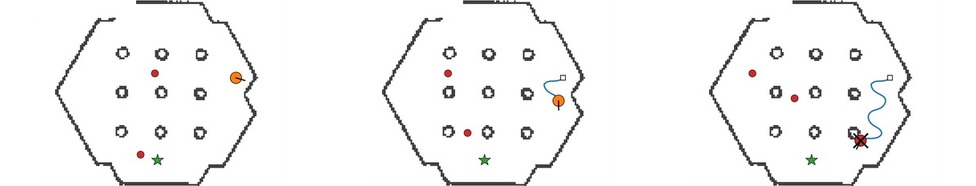}
  \end{tabular}
\end{minipage}
&
\begin{tikzpicture}[baseline=(current bounding box.center)]
\begin{groupplot}[group style={group size=3 by 3, horizontal sep=0.16cm, vertical sep=0.42cm,
    x descriptions at=edge bottom, y descriptions at=edge left}, dm,
  width=3.72cm, height=2.62cm,
  title style={font=\fontsize{6.3}{6.8}\selectfont\bfseries, yshift=-7.5pt, text depth=1pt, text height=4.6pt},
  xmode=log, xmin=20, xmax=6000,
  xtick={25,100,400,1600}, xticklabels={0,100,400,1.6k},
  ymin=0, ymax=118, ytick={0,50,100},
  clip mode=individual,
]
\nextgroupplot[title={Moving Goal}]
    \fill[dmlate, opacity=0.07] (axis cs:50,0) rectangle (axis cs:6000,118);
  \draw[dmlate, line width=0.5pt, densely dashed] (axis cs:50,0) -- (axis cs:50,118);
  \node[anchor=north east, font=\fontsize{6}{6.4}\selectfont\bfseries, text=dmlate, inner sep=1.6pt] at (rel axis cs:0.99,0.97) {50\,ms};
  \addplot[d-movgoal, solid, line width=1.1pt] table[x=x, y=rel] {figures/data/fixed_movgoal.dat};
  \addplot[d-movgoal, solid, only marks, mark=*, mark size=1.7pt, mark options={solid, fill=white, line width=0.8pt}]
    table[x=x, y=rel, restrict expr to domain={\thisrow{ms}}{50:50}] {figures/data/fixed_movgoal.dat};
\nextgroupplot[title={Moving Object}]
    \fill[dmlate, opacity=0.07] (axis cs:100,0) rectangle (axis cs:6000,118);
  \draw[dmlate, line width=0.5pt, densely dashed] (axis cs:100,0) -- (axis cs:100,118);
  \node[anchor=north east, font=\fontsize{6}{6.4}\selectfont\bfseries, text=dmlate, inner sep=1.6pt] at (rel axis cs:0.99,0.97) {100\,ms};
  \addplot[d-movobj, solid, line width=1.1pt] table[x=x, y=rel] {figures/data/fixed_movobj.dat};
  \addplot[d-movobj, solid, only marks, mark=*, mark size=1.7pt, mark options={solid, fill=white, line width=0.8pt}]
    table[x=x, y=rel, restrict expr to domain={\thisrow{ms}}{100:100}] {figures/data/fixed_movobj.dat};
\nextgroupplot[title={Bimanual}]
    \fill[dmlate, opacity=0.07] (axis cs:100,0) rectangle (axis cs:6000,118);
  \draw[dmlate, line width=0.5pt, densely dashed] (axis cs:100,0) -- (axis cs:100,118);
  \node[anchor=north east, font=\fontsize{6}{6.4}\selectfont\bfseries, text=dmlate, inner sep=1.6pt] at (rel axis cs:0.99,0.97) {100\,ms};
  \addplot[d-aloha, solid, line width=1.1pt] table[x=x, y=rel] {figures/data/fixed_aloha.dat};
  \addplot[d-aloha, solid, only marks, mark=*, mark size=1.7pt, mark options={solid, fill=white, line width=0.8pt}]
    table[x=x, y=rel, restrict expr to domain={\thisrow{ms}}{100:100}] {figures/data/fixed_aloha.dat};
\nextgroupplot[title={Mobile Manip.}]
    \fill[dmlate, opacity=0.07] (axis cs:100,0) rectangle (axis cs:6000,118);
  \draw[dmlate, line width=0.5pt, densely dashed] (axis cs:100,0) -- (axis cs:100,118);
  \node[anchor=north east, font=\fontsize{6}{6.4}\selectfont\bfseries, text=dmlate, inner sep=1.6pt] at (rel axis cs:0.99,0.97) {100\,ms};
  \addplot[d-mobile, solid, line width=1.1pt] table[x=x, y=rel] {figures/data/fixed_mobile.dat};
  \addplot[d-mobile, solid, only marks, mark=*, mark size=1.7pt, mark options={solid, fill=white, line width=0.8pt}]
    table[x=x, y=rel, restrict expr to domain={\thisrow{ms}}{100:100}] {figures/data/fixed_mobile.dat};
\nextgroupplot[title={LIBERO-Spatial}]
    \fill[dmlate, opacity=0.07] (axis cs:300,0) rectangle (axis cs:6000,118);
  \draw[dmlate, line width=0.5pt, densely dashed] (axis cs:300,0) -- (axis cs:300,118);
  \node[anchor=north east, font=\fontsize{6}{6.4}\selectfont\bfseries, text=dmlate, inner sep=1.6pt] at (rel axis cs:0.99,0.97) {300\,ms};
  \addplot[d-spatial, solid, line width=1.1pt] table[x=x, y=rel] {figures/data/fixed_spatial.dat};
  \addplot[d-spatial, solid, only marks, mark=*, mark size=1.7pt, mark options={solid, fill=white, line width=0.8pt}]
    table[x=x, y=rel, restrict expr to domain={\thisrow{ms}}{300:300}] {figures/data/fixed_spatial.dat};
\nextgroupplot[title={LIBERO-10}]
    \fill[dmlate, opacity=0.07] (axis cs:400,0) rectangle (axis cs:6000,118);
  \draw[dmlate, line width=0.5pt, densely dashed] (axis cs:400,0) -- (axis cs:400,118);
  \node[anchor=north east, font=\fontsize{6}{6.4}\selectfont\bfseries, text=dmlate, inner sep=1.6pt] at (rel axis cs:0.99,0.97) {400\,ms};
  \addplot[d-libero10, solid, line width=1.1pt] table[x=x, y=rel] {figures/data/fixed_libero10.dat};
  \addplot[d-libero10, solid, only marks, mark=*, mark size=1.7pt, mark options={solid, fill=white, line width=0.8pt}]
    table[x=x, y=rel, restrict expr to domain={\thisrow{ms}}{400:400}] {figures/data/fixed_libero10.dat};
\nextgroupplot[title={Navigation}]
    \fill[dmlate, opacity=0.07] (axis cs:1000,0) rectangle (axis cs:6000,118);
  \draw[dmlate, line width=0.5pt, densely dashed] (axis cs:1000,0) -- (axis cs:1000,118);
  \node[anchor=south east, font=\fontsize{6}{6.4}\selectfont\bfseries, text=dmlate, inner sep=1.6pt] at (axis cs:1000,1) {1\,s};
  \addplot[d-nav, solid, line width=1.1pt] table[x=x, y=rel] {figures/data/fixed_nav.dat};
  \addplot[d-nav, solid, only marks, mark=*, mark size=1.7pt, mark options={solid, fill=white, line width=0.8pt}]
    table[x=x, y=rel, restrict expr to domain={\thisrow{ms}}{1000:1000}] {figures/data/fixed_nav.dat};
\nextgroupplot[xlabel={End-to-End Time of Every Output (ms)},title={WidowX}]
    \fill[dmlate, opacity=0.07] (axis cs:1600,0) rectangle (axis cs:6000,118);
  \draw[dmlate, line width=0.5pt, densely dashed] (axis cs:1600,0) -- (axis cs:1600,118);
  \node[anchor=south east, font=\fontsize{6}{6.4}\selectfont\bfseries, text=dmlate, inner sep=1.6pt] at (axis cs:1600,1) {1.6\,s};
  \addplot[d-widowx, solid, line width=1.1pt] table[x=x, y=rel] {figures/data/fixed_widowx.dat};
  \addplot[d-widowx, solid, only marks, mark=*, mark size=1.7pt, mark options={solid, fill=white, line width=0.8pt}]
    table[x=x, y=rel, restrict expr to domain={\thisrow{ms}}{1600:1600}] {figures/data/fixed_widowx.dat};
\nextgroupplot[
  title={(c) Co-Run:\,\textcolor[RGB]{33,102,172}{Spatial}\,/\,\textcolor[RGB]{214,96,77}{Mov.\,Obj.}},
  xmode=normal, xmin=-0.6, xmax=3.6, ybar=0.4pt, bar width=4.3pt,
  xtick={0,1,2,3}, xticklabels={On\\Time, {LLM,\\Vision}, {LLM,\\CPU}, All\\Three},
  x tick label style={font=\fontsize{5.4}{5.6}\selectfont, align=center, inner sep=1pt},
  xtick style={draw=none},
  error bars/y dir=both, error bars/y explicit, error bars/error bar style={line width=0.3pt, black!55},
  error bars/error mark=none,
]
  \addplot[fill={rgb,255:red,33;green,102;blue,172}, draw=none]
    table[x=i, y=spatial, y error minus expr=\thisrow{spatial}-\thisrow{slo}, y error plus expr=\thisrow{shi}-\thisrow{spatial}] {figures/data/contention.dat};
  \addplot[fill={rgb,255:red,214;green,96;blue,77}, draw=none]
    table[x=i, y=movobj, y error minus expr=\thisrow{movobj}-\thisrow{mlo}, y error plus expr=\thisrow{mhi}-\thisrow{movobj}] {figures/data/contention.dat};
\end{groupplot}
\node[rotate=90, anchor=south, font=\scriptsize, inner sep=1pt] at ($(group c1r2.west)+(-0.56cm,0)$) {Task Success vs.\ No Delay (\%)};
\node[anchor=south, font=\scriptsize\bfseries] at ($(group c1r1.north west)!0.5!(group c3r1.north east)+(0,0.3cm)$)
  {(b) Task Success vs.\ End-to-End Time: Every Task Has Its Own Deadline};
\end{tikzpicture}
\end{tabular}
\vspace{-0.5em}
\caption{Late outputs make tasks fail: (a)~one episode per setting with every output on time and late, (b)~task success vs.\ end-to-end time (dashed line: deadline), and (c)~task success with co-running workloads (an LLM, a vision model, and CPU jobs) and no GPU scheduler.}
\label{fig:mot-deadlines-matter}
\end{figure*}
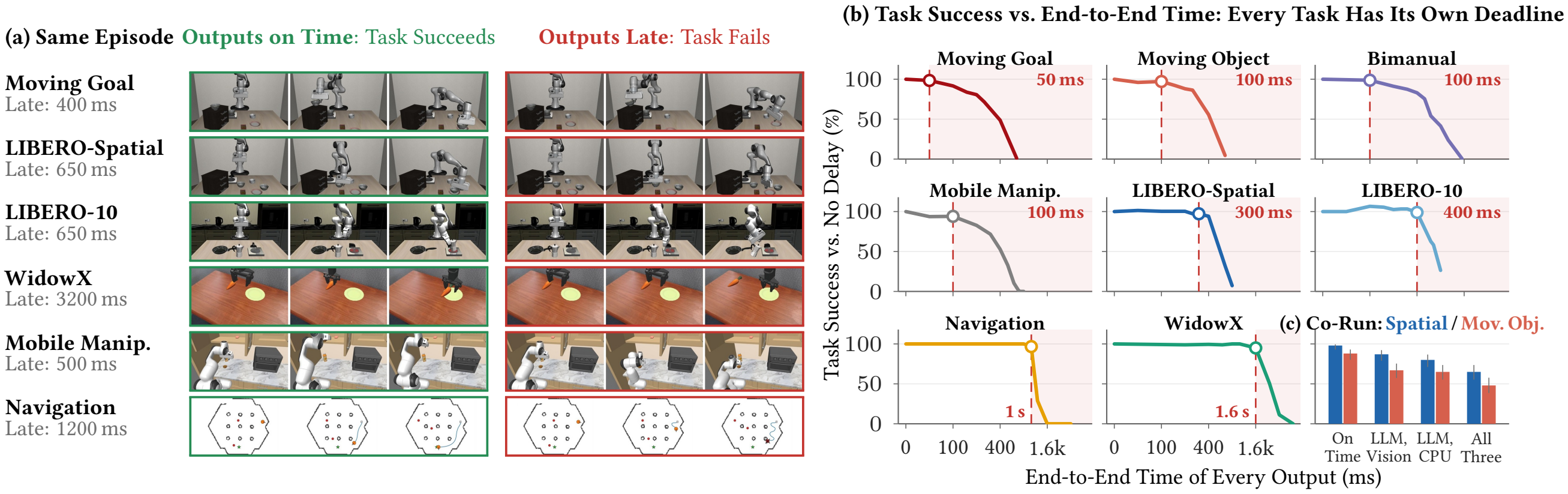

%% file: figures/mot_miss_share.tex
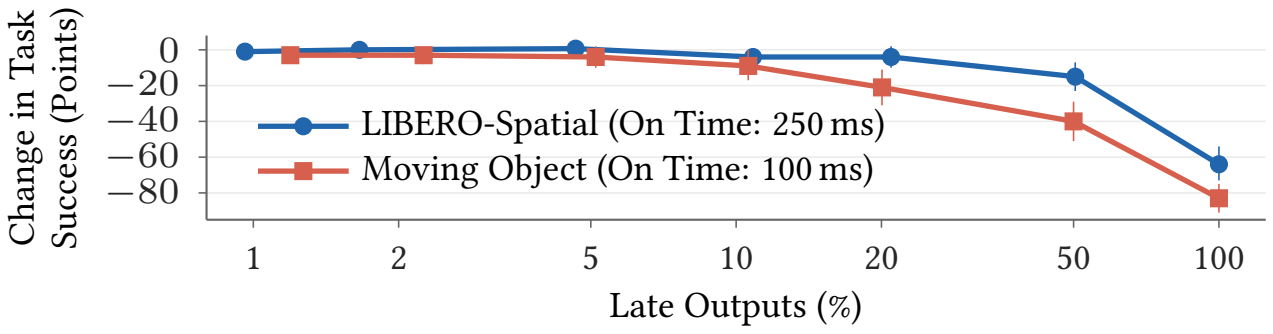
\begin{figure}[t]
\centering
\begin{tikzpicture}
\begin{axis}[
  width=0.98\columnwidth, height=2.8cm,
  axis lines=left, axis line style={line width=0.4pt, black!60, -},
  xmode=log, xmin=0.8, xmax=125,
  xtick={1,2,5,10,20,50,100}, xticklabels={1,2,5,10,20,50,100},
  minor tick style={draw=none},
  ymin=-95, ymax=8, ytick={-80,-60,-40,-20,0},
  tick label style={font=\scriptsize, text=black!85}, label style={font=\scriptsize},
  tick align=outside, major tick length=1.5pt, tick style={black!60, line width=0.3pt},
  ymajorgrids, grid style={black!8, line width=0.3pt},
  xlabel={Late Outputs (\%)}, ylabel={Change in Task\\Success (Points)},
  ylabel style={align=center, yshift=-3pt}, xlabel style={yshift=3pt},
  legend style={font=\scriptsize, draw=none, fill=none, at={(0.03,0.05)}, anchor=south west,
                legend cell align=left, row sep=-2pt},
  clip mode=individual,
]
  \addplot[line width=1.0pt, color={rgb,255:red,33;green,102;blue,172}, mark=*, mark size=1.2pt,
           error bars/.cd, y dir=both, y explicit, error bar style={line width=0.3pt}, error mark=none]
    table[x=miss, y=diff, y error minus expr=\thisrow{diff}-\thisrow{dlo}, y error plus expr=\thisrow{dhi}-\thisrow{diff}]
    {figures/data/spatial_iid_L.dat};
  \addlegendentry{LIBERO-Spatial (On Time: 250\,ms)}
  \addplot[line width=1.0pt, color={rgb,255:red,214;green,96;blue,77}, mark=square*, mark size=1.2pt,
           error bars/.cd, y dir=both, y explicit, error bar style={line width=0.3pt}, error mark=none]
    table[x=miss, y=diff, y error minus expr=\thisrow{diff}-\thisrow{dlo}, y error plus expr=\thisrow{dhi}-\thisrow{diff}]
    {figures/data/movobj_iid_L.dat};
  \addlegendentry{Moving Object (On Time: 100\,ms)}
\end{axis}
\end{tikzpicture}
\caption{Change in task success when a share of the outputs is late, compared with no late output. A late output takes 650\,ms. Error bars: 95\% interval.}
\label{fig:mot:miss-share}
\end{figure}

%% file: figures/mot_pairs.tex
\definecolor{prdef}{RGB}{0,0,0}%
\definecolor{prorion}{RGB}{204,121,167}%
\providecolor{cpuev}{RGB}{213,94,0}%
\providecolor{cpulavd}{RGB}{0,158,115}%
\providecolor{cpufifo}{RGB}{0,114,178}%
\providecolor{cpudl}{RGB}{120,120,120}%
\definecolor{rtTerra}{HTML}{E07A5F}
\definecolor{rtPlum}{HTML}{7B2D8E}
\definecolor{rtTan}{HTML}{D4A373}
\definecolor{rtSage}{HTML}{52A886}
\definecolor{rtNavy}{HTML}{163E64}
\definecolor{rtIce}{HTML}{A6CAEC}
\begin{figure}[t]
  \centering
  \pgfplotsset{
    prpanel/.style={
      font=\fontfamily{Roboto-LF}\selectfont,
      scale only axis, width=2.95cm, height=1.42cm,
      axis line style={draw=black, line width=0.85pt},
      tick style={draw=black, line width=0.5pt}, tick align=outside, major tick length=2pt,
      xtick pos=left, ytick pos=left,
      label style={font=\fontfamily{Roboto-LF}\selectfont\scriptsize},
      tick label style={font=\fontfamily{Roboto-LF}\selectfont\scriptsize},
      ylabel style={yshift=-3pt, align=center}, xlabel style={yshift=3pt},
      ymajorgrids, grid style={draw=black!18, dashed, line width=0.4pt},
      clip=false,
      title style={font=\fontfamily{Roboto-LF}\selectfont\scriptsize\bfseries, yshift=-4pt}},
    prbars/.style={prpanel, xmin=0.2, xmax=6.3, xtick={0.75,2.4,4.65}, xticklabels={Default, Orion, REEF-lite},
      xtick style={draw=none},
      xlabel={GPU Scheduler}, ybar, bar width=5.8pt, bar shift=0pt,
      nodes near coords, point meta=y,
      every node near coord/.append style={font=\fontfamily{Roboto-LF}\selectfont\fontsize{5.0}{5.0}\selectfont, inner sep=0.8pt, text=black,
        /pgf/number format/.cd, fixed, precision=0, assume math mode=true}},
    bDEF/.style={draw=black, fill=rtTerra, line width=0.6pt},
    bOR/.style={draw=black, fill=rtPlum, line width=0.6pt},
    bEV/.style={draw=black, fill=rtTan, line width=0.6pt},
    bLAVD/.style={draw=black, fill=rtSage, line width=0.6pt},
    bFIFO/.style={draw=black, fill=rtNavy, line width=0.6pt},
    bDL/.style={draw=black, fill=rtIce, line width=0.6pt},
  }
  \newcommand{\prsep}{%
    \draw[black!22, line width=0.4pt, dashed]
      (axis cs:1.62,\pgfkeysvalueof{/pgfplots/ymin}) -- (axis cs:1.62,\pgfkeysvalueof{/pgfplots/ymax})
      (axis cs:3.05,\pgfkeysvalueof{/pgfplots/ymin}) -- (axis cs:3.05,\pgfkeysvalueof{/pgfplots/ymax});}
  \begin{tikzpicture}
    \begin{axis}[prbars, name=qc,
        ymin=0, ymax=100, ytick={0,25,50,75,100},
        ylabel={Planner Throughput\\(\% of Alone)},
        title={(a) LLM Task Planner ($\uparrow$ Better)},
        legend columns=3, legend cell align=left, area legend,
        legend image code/.code={\draw[#1, draw=black, line width=0.65pt, bar width=0pt] (0cm,-0.07cm) rectangle (0.17cm,0.07cm);},
        legend style={font=\fontfamily{Roboto-LF}\selectfont\fontsize{5.5}{6.4}\selectfont, draw=none, fill=none, inner sep=0pt,
          at={($(current axis.north west)+(-0.98cm,0.44cm)$)}, anchor=south west,
          row sep=-1pt,
          /tikz/every even column/.append style={column sep=4.5pt},
          /tikz/every odd column/.append style={column sep=1.5pt}}]
      \prsep
      \addplot[bDEF]  coordinates {(0.75,70)}; \addlegendentry{VLA Priority + Default}
      \addplot[bOR]   coordinates {(2.4,61)}; \addlegendentry{VLA Priority + Orion}
      \addplot[bEV]   coordinates {(3.6,69)}; \addlegendentry{EEVDF + REEF-lite}
      \addplot[bLAVD] coordinates {(4.3,71)}; \addlegendentry{\texttt{scx\_lavd} + REEF-lite}
      \addplot[bFIFO] coordinates {(5.0,59)}; \addlegendentry{VLA Priority + REEF-lite}
      \addplot[bDL]   coordinates {(5.7,66)}; \addlegendentry{\texttt{SCHED\_DEADLINE} + REEF-lite}
    \end{axis}
    \begin{axis}[prbars, name=qd, at={($(qc.north east)+(1.3cm,0)$)}, anchor=north west,
        ymin=0, ymax=382, ytick={0,100,200,300},
        ylabel={Median Chunk\\Time (ms)},
        title={(b) $\pi_{0.5}$ Chunk Time ($\downarrow$ Better)}]
      \prsep
      \addplot[bDEF, nodes near coords={}] coordinates {(0.75,370)};
      \addplot[bOR]   coordinates {(2.4,209.6)};
      \addplot[bEV]   coordinates {(3.6,249.9)};
      \addplot[bLAVD] coordinates {(4.3,227.8)};
      \addplot[bFIFO] coordinates {(5.0,208.3)};
      \addplot[bDL]   coordinates {(5.7,207.7)};
      \fill[white] ($(axis cs:0.75,270)+(-4pt,-1.6pt)$) -- ($(axis cs:0.75,270)+(4pt,1.0pt)$)
                -- ($(axis cs:0.75,270)+(4pt,3.0pt)$) -- ($(axis cs:0.75,270)+(-4pt,0.4pt)$) -- cycle;
      \draw[black, line width=0.55pt] ($(axis cs:0.75,270)+(-4pt,-1.6pt)$) -- ($(axis cs:0.75,270)+(4pt,1.0pt)$)
                ($(axis cs:0.75,270)+(-4pt,0.4pt)$) -- ($(axis cs:0.75,270)+(4pt,3.0pt)$);
      \node[font=\fontfamily{Roboto-LF}\selectfont\fontsize{5.1}{5.1}\selectfont\bfseries, anchor=west, inner sep=0.6pt, fill=white, text=black] at ($(axis cs:0.75,352)+(4.5pt,0)$) {648};
      \draw[red, line width=0.7pt, dashed] (axis cs:0.2,300) -- (axis cs:6.3,300);
      \node[font=\fontfamily{Roboto-LF}\selectfont\fontsize{5.0}{5.0}\selectfont, anchor=east, inner sep=0.6pt, fill=white, text=red!85!black] (dl) at (axis cs:6.22,356) {Deadline: 300\,ms};
      \draw[red, line width=0.7pt, dashed] ($(dl.west)+(-7pt,0)$) -- ($(dl.west)+(-1pt,0)$);
      \draw[black, line width=0.65pt, densely dotted] (axis cs:0.2,195.92) -- (axis cs:6.3,195.92);
      \node[font=\fontfamily{Roboto-LF}\selectfont\fontsize{5.0}{5.0}\selectfont, anchor=east, inner sep=0.6pt, fill=white, text=black] (al) at (axis cs:6.22,320) {Alone: 196\,ms};
      \draw[black, line width=0.65pt, densely dotted] ($(al.west)+(-7pt,0)$) -- ($(al.west)+(-1pt,0)$);
    \end{axis}
    \begin{axis}[
        font=\fontfamily{Roboto-LF}\selectfont,
        name=qe, at={($(qc.south west)+(0,-1.82cm)$)}, anchor=north west,
        scale only axis, width=7.20cm, height=1.12cm,
        xmin=0.45, xmax=2.55, ymin=0, ymax=118,
        axis line style={draw=black, line width=0.85pt},
        tick style={draw=black, line width=0.5pt}, tick align=outside, major tick length=2pt,
        xtick pos=left, ytick pos=left,
        xtick={1,2},
        xticklabels={{VLA Priority\\[-1pt]\fontsize{5.4}{6}\selectfont(\texttt{SCHED\_FIFO} [$\pi_{0.5}\,{>}\,\mathrm{rest}$])},
                     {SLAM Priority\\[-1pt]\fontsize{5.4}{6}\selectfont(\texttt{SCHED\_FIFO} [$\mathrm{SLAM}\,{>}\,\pi_{0.5}\,{>}\,\mathrm{rest}$])}},
        ytick={0,50,100},
        ylabel={Rate (\%)},
        label style={font=\fontfamily{Roboto-LF}\selectfont\scriptsize},
        tick label style={font=\fontfamily{Roboto-LF}\selectfont\scriptsize},
        xticklabel style={font=\fontfamily{Roboto-LF}\selectfont\fontsize{6.1}{6.9}\selectfont, align=center},
        ylabel style={yshift=-3pt},
        ymajorgrids, grid style={draw=black!18, dashed, line width=0.4pt},
        extra x ticks={1.5}, extra x tick labels={}, extra x tick style={grid=major, major tick length=0pt},
        xtick style={draw=none}, clip=false,
        title={(c) Study 2: Fixed Priorities under Wall-Clock Control (2 SLAMs)},
        title style={font=\fontfamily{Roboto-LF}\selectfont\scriptsize\bfseries, yshift=8pt},
        ybar=4pt, bar width=16pt,
        legend columns=2, legend cell align=left, area legend,
        legend image code/.code={\draw[#1, draw=black, line width=0.65pt, bar width=0pt] (0cm,-0.07cm) rectangle (0.17cm,0.07cm);},
        legend style={font=\fontfamily{Roboto-LF}\selectfont\fontsize{5.8}{6.6}\selectfont, draw=none, fill=none,
          inner sep=0pt, at={(0.5,1.03)}, anchor=south,
          /tikz/every even column/.append style={column sep=10pt}},
      ]
      \addplot[draw=black, fill=rtNavy, line width=0.65pt,
               nodes near coords={\pgfmathprintnumber[fixed,precision=1,fixed zerofill]{\pgfplotspointmeta}\%},
               every node near coord/.append style={font=\fontfamily{Roboto-LF}\selectfont\fontsize{5.5}{5.5}\selectfont\bfseries,
                 inner sep=1.2pt, text=rtNavy}]
        coordinates {(1,\wcPiTopSucc) (2,\wcBothSucc)};
      \addlegendentry{VLA Task Success ($\uparrow$)}
      \addplot[draw=black, fill=rtTerra, line width=0.65pt,
               nodes near coords, point meta=explicit symbolic,
               every node near coord/.append style={font=\fontfamily{Roboto-LF}\selectfont\fontsize{5.5}{5.5}\selectfont\bfseries,
                 inner sep=1.2pt, text=rtTerra!80!black}]
        coordinates {(1,42.1)[\wcPiTopSlam\%] (2,0.3)[\wcBothSlam\%]};
      \addlegendentry{SLAM Late/Dropped ($\downarrow$)}
    \end{axis}
  \end{tikzpicture}
  \caption{Six pairs of CPU and GPU schedulers (a, b) and two fixed priority
    orders (c): (a)~throughput of the LLM task planner,
    (b)~median chunk time of $\pi_{0.5}$, and (c)~task success of $\pi_{0.5}$
    and ORB-SLAM3 frames that are late or dropped. Default: no GPU scheduler.}
  \label{fig:mot:pairs}
\end{figure}
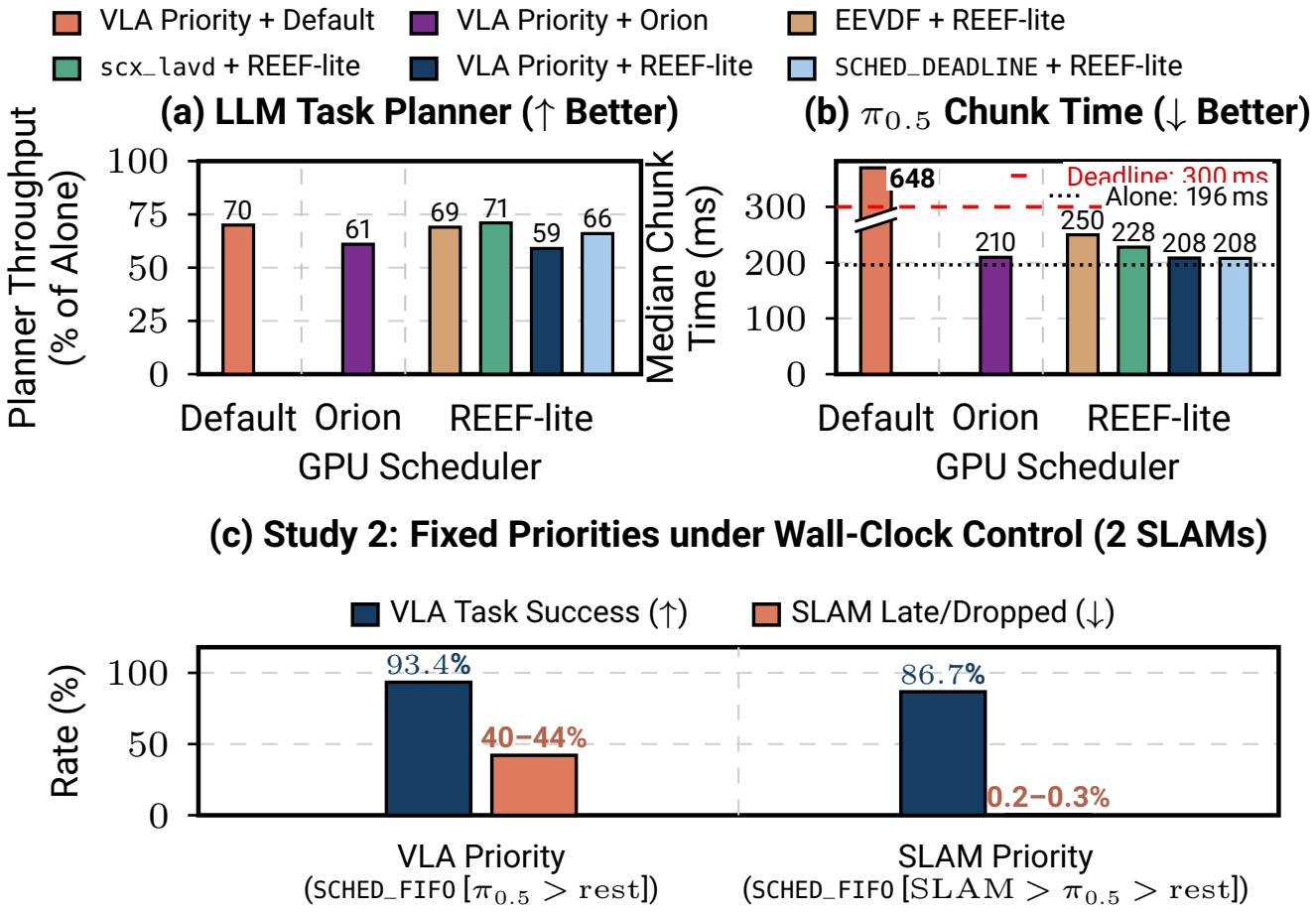

%% file: sections/overview.tex
\section{Phoenix}
\label{sec:overview}
\begingroup
\hypersetup{linkcolor=.}
Phoenix is a cooperative CPU-GPU scheduler that automatically discovers
deadlines from task success offline and enforces them online. \chg{On a
heterogeneous CPU-GPU system,} Phoenix uses each pipeline's deadline to schedule CPU
threads, limit memory interference, and decide when best-effort work can share
the GPU (Figure~\ref{fig:intro:overview}).

\noindent\textbf{Discovering Deadlines Offline.} First, the offline
profiler measures how much delay a pipeline tolerates by running the robot's
task in simulation (Figure~\ref{fig:intro:overview}, top). Within each
trial, it repeatedly pauses the pipeline for a fixed duration (the
\emph{injected pause}). Across trials, it increases that duration and
compares task outcomes with those from trials without a pause. The profiler
selects the longest pause that passes the task's check along with every
shorter tested pause (\S\ref{sec:design:profile}). When one pipeline uses
another's output, the profiler selects their pauses jointly, because their
delays add up (\S\ref{sec:design:joint}).
To obtain the \emph{discovered deadline}, the profiler adds the selected
pause to the time of the pipeline's own work. It measures that time per
frame in trials without a pause and uses the 99th percentile.

\noindent\textbf{Leveraging Discovered Deadlines Online.} Second, while the
robot runs its task, Phoenix uses each pipeline's deadline in three ways
(Figure~\ref{fig:intro:overview}, bottom): it schedules CPU threads, limits
memory interference, and decides when best-effort work can share the GPU.
The \emph{deadline manager}, a user-space process, splits the pipeline's
deadline across stages using their measured CPU time per frame. Each stage
has a \emph{sub-deadline}, the time by which it must finish
(\S\ref{sec:design:agent}). Its \emph{slack} is the time until that
sub-deadline minus its estimated remaining work. The CPU scheduler favors
the ready pipeline thread with the least slack
(\S\ref{sec:design:cpu}). When the slack of an active pipeline falls below a
threshold, the memory throttler limits the CPU time of memory-intensive
best-effort threads (\S\ref{sec:design:mem}). The GPU scheduler defers new
best-effort kernels when further sharing would put a pipeline's GPU request
at risk of missing its own deadline (\S\ref{sec:design:gpu}).

\noindent\textbf{Reusing a discovered deadline.} For a given robot and
environment, Phoenix profiles each pipeline once per group of tasks and
reuses the deadline as co-running workloads change. The reason is our
\emph{key observation}: an injected pause costs at least as much task success
as a co-running workload that causes the same delay. For example, under a CPU
co-running workload that causes a delay of \coruCpuDelay\,ms, a VLA pipeline
keeps a task success of \coruCpuSucc\%, compared with \coruInjAtCpu\% under
injected pauses (five LIBERO-Spatial tasks). On one GPU, discovery takes 2--5
hours for one group of LIBERO tasks and about 3.6 hours for Nav2.

\noindent\textbf{What Phoenix requires.} Phoenix requires \emph{no}
changes to the operating system kernel, the GPU driver, or the robotics
framework. Three mechanisms make this possible. First, the CPU scheduler
uses \texttt{sched\_ext}, which loads a scheduler into an unmodified Linux
kernel. Second, the GPU scheduler intercepts the calls of best-effort GPU
processes to HIP~\cite{amd2026hip}, the GPU programming interface of AMD,
through \texttt{LD\_PRELOAD}.
Third, the profiler and the deadline manager act on whole processes: the
profiler pauses them with signals, and the deadline manager finds the
processes of a pipeline by name. The only change to the code of a pipeline
marks its GPU requests and publishes their deadlines
(\S\ref{sec:design:gpu}).
\endgroup

%% file: sections/design.tex
\begingroup
\hypersetup{linkcolor=.,citecolor=.}
\begin{figure*}[t]
  \centering
  \input{figures/system_overview.tex}
  \caption{Detailed Design of Phoenix. The profiler pauses pipelines and checks task outcomes
    to discover deadlines (steps~1--5). Stage sub-deadlines guide CPU scheduling
    and memory throttling (steps~6--10). The GPU scheduler uses a deadline
    measured from the start of each request (step~11).}
  \label{fig:design}
\end{figure*}
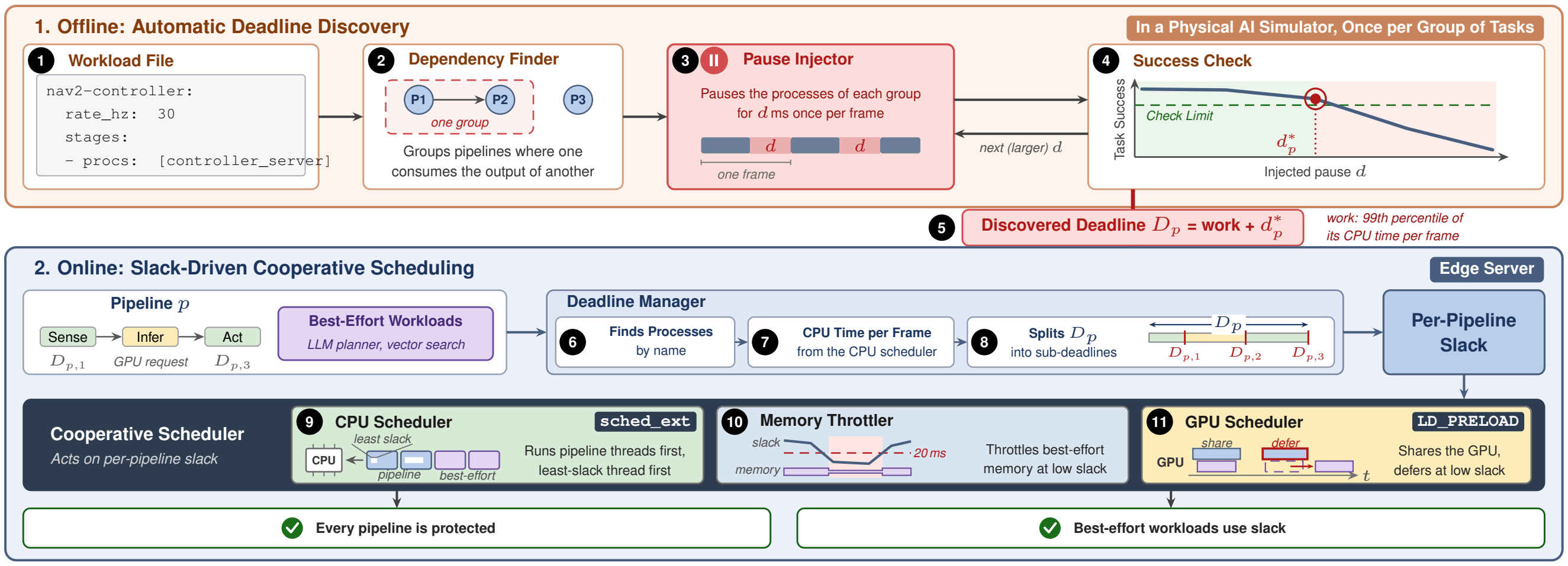

\section{Phoenix: Detailed Design}
\label{sec:design}

\begin{draft}
This section describes the five components of Phoenix in the order of
Figure~\ref{fig:design}: (i)~the offline profiler
(\S\ref{sec:design:workload}--\S\ref{sec:design:joint}), (ii)~the deadline
manager (\S\ref{sec:design:agent}), (iii)~the CPU scheduler
(\S\ref{sec:design:cpu}), (iv)~the memory throttler (\S\ref{sec:design:mem}),
and (v)~the GPU scheduler (\S\ref{sec:design:gpu}).
\end{draft}

\subsection{Workload Description}
\label{sec:design:workload}

\begin{draft}

\hs{The workload file~\circled{1} describes the set of deadline-based pipelines
of one Physical AI system. Each pipeline description consists of the
pipeline's frame rate (the inverse of its \emph{period}, the time between
frames) and its stages.} The developer splits each pipeline into stages and
runs each stage as one or more processes. \hs{A stage runs once per frame.
Thus, stages that run at different rates belong to different pipelines.
Phoenix profiles dependent pipelines together (\S\ref{sec:design:joint}).}
The file names a process by its name or by a part of its command line.
Phoenix gives each process one sub-deadline, so a process belongs to one
stage, and a pipeline that runs as one process forms one stage. A stage can be
any program, and stages can exchange data through any mechanism, such as
ROS~2 topics, sockets, or shared memory. The developer does not list the data
links between stages, because the deadline manager sets each sub-deadline as
an offset from the estimated frame start (\S\ref{sec:design:agent}). \hs{The
file can also list dependencies between pipelines that the dependency finder
misses (\S\ref{sec:design:profile}).}

\end{draft}

\subsection{Discovering Deadlines Offline}
\label{sec:design:profile}
\begin{draft}
The profiler uses the workload's data flow to identify which pipelines
are interdependent. It measures how much delay the task tolerates by pausing
one pipeline $p$ at a time, then tests dependent pipelines together
(\S\ref{sec:design:joint}).

\noindent\textbf{Finding dependencies.} The dependency finder \circled{2}
\hs{reads the data links that the workload declares, where a data link
connects a process that sends data to a process that receives it.} The finder
follows \hs{these} links from each pipeline and records a dependency when a path
first reaches another pipeline. Each connected component forms a
\emph{dependency group}. \hs{The finder} works with any framework for which a graph
reader can supply \hs{the data} links. For example, in ROS~2, \hs{each link goes from a
publisher of a topic to a subscriber of that topic.}

\noindent\textbf{Pause injection.} \hs{The developer supplies a \emph{task
command} that runs one task and reports success and duration.
While it runs,} the pause injector
\circled{3} repeatedly stops all threads of \hs{pipeline} $p$ with \texttt{SIGSTOP} for
$d$\,ms and lets them run for one period. Across trials, it increases the
\emph{injected pause} $d$.

\noindent\textbf{Success check.} The profiler \circled{4} compares each
pause with trials without a pause. On LIBERO, where the VLA model ($\pi_{0.5}$) can fail
even without a pause, it rejects a pause only if success drops by more than
5 percentage points.
For Nav2, every mission must succeed and median mission time may increase
by at most 10\% (the \emph{slowdown budget}).
The \emph{success check curve} shows the task success rate at each
pause duration when the profiler pauses only pipeline $p$.
The \emph{solo limit} $d^*_p$ is the
longest tested pause that passes the success check.

\noindent\textbf{Deadline.} The discovered deadline \circled{5} combines
the pipeline's work per period, $c_p$, and its selected pause, $d_p$:
\mbox{$D_p = \lceil c_p + d_p \rceil$\,ms}.
An independent pipeline uses its solo limit, $d_p=d^*_p$. A dependent pipeline uses a
jointly tested $d_p\le d^*_p$. The profiler measures the \emph{work term}
$c_p$ without injected pauses. For LIBERO, it takes the largest per-round
99th percentile of elapsed time per VLA model call or ORB-SLAM3 frame.
For Nav2, it uses the 99th percentile of total thread CPU time per period.

\end{draft}

\begin{draft}
\end{draft}

\subsection{Profiling Dependent Pipelines Together}
\label{sec:design:joint}
\begin{draft}

\hs{For dependent pipelines, solo limits found by pausing one pipeline at a
time can together exceed the slowdown budget (\S\ref{sec:mot:learn}). Thus,
Phoenix splits the budget among them.} A longer pause gives the scheduler
more time \hs{for} other work before \hs{the} deadline. The goal \hs{is} to
keep as much of each \hs{solo limit} as the budget allows. Phoenix therefore
selects and tests a combination of pauses for each dependency group.

Let $G$ denote a dependency group \hs{(\S\ref{sec:design:profile})}.
\hs{Let $M_0$ denote the median mission time without
pauses.} To estimate the cost $s_p(d)$ of pausing pipeline $p$ for $d$\,ms, the
profiler takes the largest increase \hs{over $M_0$ that it observes} when it pauses
only $p$ for $d$\,ms or less.
For each pipeline $p$ in $G$, the profiler considers
the pause durations it tested up to the solo limit $d^*_p$. A \emph{candidate}
is one combination of these durations, with one pause $d_p$ for each
pipeline in $G$. The profiler adds the individual pause costs to predict the group's
slowdown. Among candidates within the budget, it chooses the one with the
largest sum of retained fractions $\sum_{p \in G} d_p/d^*_p$.
The \hs{retained fraction} $d_p/d^*_p$ is the share of its solo limit that
pipeline $p$ keeps.
Thus, the chosen candidate shortens the pauses that add a large slowdown
per unit of $d_p/d^*_p$. It keeps the pauses that add little slowdown.

\hs{For Nav2,} the solo limits of the
controller, planner, and control loop \hs{(50, 100, and 10\,ms)} add 5.6, 1.6, and about 0\,s to the
median mission time. Cutting only the controller's pause from 50 to 25\,ms
lets the planner and control loop keep their full 100 and 10\,ms pauses.
The predicted slowdown is 4.4\,s, within the 6.5\,s budget (10\% of $M_0$).

\end{draft}

\subsection{Splitting Deadlines Online}
\label{sec:design:agent}
\begin{draft}
For every pipeline, the deadline manager estimates
frame starts from the configured frame rate and uses each stage's CPU time
per frame to set its sub-deadline.

\noindent\textbf{Pipeline discovery.} Every 250\,ms, the manager scans
\texttt{/proc} for the process names in the workload file \circled{6}.
Their threads are \emph{deadline threads}. On finding a pipeline, it starts
a periodic \emph{grid}. Each grid tick is an estimated frame start $t_f$.

\noindent\textbf{Stage monitor.} At each grid tick, the manager reads
the scheduler's CPU time measurements for each process over the preceding
interval \circled{7}. Let $c_i$ be the CPU time of stage $i$ in the last
frame. The manager tracks a moving average $m_i \leftarrow 0.24\,c_i + 0.76\,m_i$,
which follows changes in CPU demand. It also tracks a peak estimate
$p_i \leftarrow p_i + \alpha\,(c_i - p_i)$, with $\alpha = 0.42$ if $c_i > p_i$
and $\alpha = 0.03$ otherwise. The peak estimate rises quickly and falls
slowly, to allow time for another frame with high CPU demand after one
occurs. The \emph{stage estimate} is $b_i = \max(m_i, p_i)$.

\noindent\textbf{Deadline split.} For a pipeline with $N$ stages,
$S=D_p-\sum_k b_k$ is the time left after their estimated work. When
$S\geq 0$, stage $i$ receives the sub-deadline offset
$o_i=\sum_{k\le i}b_k+0.87\,S\sum_{k\le i}k^2/\sum_{k\le N}k^2$
from $t_f$ \circled{8}.
The first term sums the estimated CPU time the first $i$ stages.
The second gives late  stages more time to absorb earlier delays and leaves 13\% of $S$ as a
margin. We tuned the fraction 0.87 with OpenEvolve~\cite{sharma2025openevolve}.
When $S<0$, the manager uses only the first term.

At each grid tick, the manager sets the sub-deadline of every process in
stage $i$ to $t_f+o_i$. It does so even if the process still works on its
previous frame. If $t_f+o_i$ has already passed, the manager uses $t_f+D_p$
instead.
A frame that starts after its grid tick can pass its grid sub-deadline and
still finish before its deadline.

\end{draft}
\begin{draft}
\end{draft}

\subsection{CPU Scheduling}
\label{sec:design:cpu}
\begin{draft}
The CPU scheduler \circled{9} gives working deadline threads precedence
on eight managed performance cores. A \emph{working thread} is a deadline
thread that does not re-enter the CPU queue immediately after calling
\texttt{sched\_yield}. Among such threads, the scheduler favors the one with the least time to spare.
Phoenix uses Linux \texttt{sched\_ext}~\cite{linux2026schedext} in
partial mode. It schedules the workload threads that the launcher places
under \texttt{sched\_ext}. Linux schedules the other threads and chooses
where best-effort threads run.

\noindent\textbf{Queue order.} The managed cores share a queue. The queue
serves working deadline threads first, the other deadline threads
(\emph{yielding threads}) second, and best-effort threads last.
Best-effort threads share CPU time by weighted virtual time~\cite{waldspurger1995stride}.

\noindent\textbf{Placement and preemption.} A waking deadline thread
can reuse entries in its previous core's private caches and translation
lookaside buffer (TLB).
The scheduler therefore places the thread on that core if it is idle or
runs best-effort work. Otherwise, the thread enters the shared queue.
The scheduler looks for another idle
core or one running best-effort work before it preempts a deadline thread.

\noindent\textbf{Least-slack rule.} Two processes with the same
sub-deadline can need different amounts of CPU time, so the scheduler orders
working threads by slack. Let $\tau$ be the time until a process's
sub-deadline, $C$ its CPU time so far this frame, and $R$ its
\emph{expected work} per frame, which the manager sets 12--15\% above the
stage estimate $b_i$ (tuned with OpenEvolve~\cite{sharma2025openevolve}).
All threads of the process share its slack, $\sigma=\tau-\max(0,R-C)$.
Once the manager publishes $R$, the queue orders working threads by
increasing slack.
When its \emph{CPU time slice} (the CPU time the
scheduler grants a thread for one turn) ends, a running thread gives its
core to a waiting working thread with less slack. When all cores run
deadline threads, an arriving deadline thread can preempt the one with the
most slack if its own slack is more than 1\,ms smaller. Without a slack
value, the scheduler favors the earlier sub-deadline and limits preemptions
per core. A waking best-effort thread cannot preempt a running deadline thread.

\noindent\textbf{Long waits.} To prevent starvation, once any thread, including a best-effort thread, has waited about 100ms, it is granted a 2ms turn.
We use $\beta=100$\,ms for the VLA and ORB-SLAM3 workload and 20\,ms for
Nav2.
\end{draft}

\subsection{Memory Throttling}
\label{sec:design:mem}
\begin{draft}
A deadline thread can run first on its core and still compete for
memory with a thread on another core. Our CPU cannot limit memory bandwidth
per thread. Instead, the memory throttler \circled{10} limits the CPU time
of memory-intensive best-effort threads when a pipeline has little slack.

The scheduler uses per-core hardware counters to rank best-effort
threads by last-level cache (LLC) misses per millisecond of their own CPU
time. It selects up to four threads, in decreasing order of miss rate,
with at least 120{,}000 misses per millisecond.

Every 10\,ms, the throttler takes the least process slack among deadline
threads that ran or waited in the queue during that interval. Below
20\,ms of slack, it limits each selected thread to 5\,ms of CPU time per
10\,ms interval. If the least slack is below 10\,ms at the next check,
the throttler holds the selected threads off the CPU for up to
50\,ms at a time. Throttling ends 20\,ms after the last interval below
the 20\,ms threshold.

\end{draft}

\subsection{GPU Scheduling}
\label{sec:design:gpu}
\begin{draft}
The GPU scheduler \circled{11} protects each \emph{GPU request} of a pipeline
(e.g., the GPU work of one action chunk of a VLA pipeline). It does not
schedule the request itself: the pipeline submits its GPU kernels unchanged,
and publishes the start, the deadline, and the end of each request
(\S\ref{sec:design:impl}). The GPU scheduler runs inside each best-effort
process, intercepts the GPU submissions of that process, and holds them back
while a request needs the GPU.

\noindent\textbf{Slack gate.} The GPU scheduler of Phoenix is the
\emph{slack gate}. It lets best-effort kernels share the GPU at the start of a
request and holds new best-effort submissions for the rest of it. When the hold
starts, up to four unfinished best-effort submissions finish. When the request
ends, the gate releases the held submissions in order. The gate chooses the
switch time so that the request still meets its deadline. When a request
starts, the pipeline publishes the time $D$ that the request has to finish,
which it takes from the discovered deadline. For example, with a 210\,ms VLA deadline,
$D=210$\,ms, regardless of how long the preceding CPU work takes. Let $T$ be
the estimated request time with submissions on hold, and $\rho$ the rate of
the request during sharing relative to its rate with submissions on hold
(at $\rho=0.5$, 2\,ms of sharing completes the work of 1\,ms on hold). If the
gate switches at time $A$ after request start, the request completes the work
of $\rho A$ before $A$ and $T-\rho A$ after it, so it ends at $A+T-\rho A$.
Setting this end time to $D-m$, with a margin $m=10$\,ms, gives
$A=(D-m-T)/(1-\rho)$. If the request ends before $A$, best-effort kernels
share the GPU for the whole request.

The gate estimates $T$ from requests with submissions on hold and $\rho$ from
requests that share the GPU, capping $\rho$ at 0.9. It holds submissions for
the whole request in two cases: (i)~$D\leq T+m$, and (ii)~$\rho+\rho_{be}<1$,
where $\rho_{be}$ is the best-effort execution rate during sharing relative
to its rate outside a request. In case (ii), the two workloads make more
aggregate progress running separately.

\noindent\textbf{REEF-lite.} Our baselines use REEF-lite, our simplified
version of REEF~\cite{han2022reef}. REEF-lite uses the same hold as the slack
gate, but from the start of \emph{every} request. REEF-lite differs from REEF
in two ways. First, REEF preempts the best-effort kernels in flight and reruns
them later, which needs driver changes and idempotent kernels. REEF-lite lets
at most four of them finish. Second, REEF runs best-effort kernels on the
compute units that the pipeline leaves unused, which needs REEF's modified GPU
runtime. REEF-lite holds them all. The first difference applies equally to
Phoenix and the baselines. The second difference favors Phoenix in planner
throughput, because the baselines hold best-effort kernels during the whole
request.
\end{draft}

\subsection{Implementation}
\label{sec:design:impl}
\begin{draft}
Phoenix runs on Linux 6.17~\cite{linux2026kernel}, ROS~2 Jazzy~\cite{ros2026jazzy},
and AMD ROCm 7.2~\cite{amd2026rocm}. Phoenix uses semantics similar to the
publisher/subscriber model of ROS~2~\cite{macenski2022ros2}: it starts each
application as a set of processes that exchange messages (A in
Figure~\ref{fig:design:impl}), and the deadline manager coordinates these
processes. Figure~\ref{fig:design:impl} shows the
online components of Phoenix and their interfaces.

\input{figures/impl_components}

\noindent\textbf{Components.} Phoenix has four components. First, the offline
profiler uses Python. Second, the deadline manager is a C++ ROS~2
node~\cite{macenski2022ros2} (2,372 lines) that runs as best-effort work on the
managed cores. Third, the CPU scheduler consists of an eBPF~\cite{rfc9669}
program (3,632 lines of C) and a 1,307-line C loader. Fourth, the GPU scheduler
(1,568 lines of C) is a library that each best-effort process loads through
\texttt{LD\_PRELOAD}. It intercepts HIP kernel launches, graph launches, and
asynchronous copies.

\noindent\textbf{Interfaces.} The components communicate through three
interfaces (B--D in Figure~\ref{fig:design:impl}). First, the deadline manager sends each process's sub-deadline to
the CPU scheduler through a BPF ring buffer. Second, the two share a
memory-mapped BPF array, in which the CPU scheduler writes each process's CPU
time this frame ($C$) and the deadline manager writes its expected work ($R$).
Third, the pipeline writes the start, end, and deadline of each GPU request
into a POSIX shared-memory segment that the GPU scheduler reads.

\noindent\textbf{Workload-specific code.} Four parts depend on the workload or
framework: the task command, the dependency graph reader, the measurement of
$c_p$, and the code that marks GPU requests and publishes their deadlines.

\noindent\textbf{Portability.} The GPU scheduler depends on
HIP~\cite{amd2026hip} only through the nine calls it intercepts, and the CUDA
API offers an equivalent for each call. We leave a CUDA version to future work.

\end{draft}

\endgroup

%% file: figures/system_overview.tex
\begin{tikzpicture}[
    x=1cm, y=1cm,
    font=\fontfamily{phv}\fontsize{6.4}{7.4}\selectfont,
    >={Stealth[length=3.4pt, width=2.8pt]},
    card/.style={rounded corners=3.5pt, line width=0.75pt},
    box/.style={rounded corners=2.2pt, line width=0.55pt},
    pill/.style={rounded corners=2pt, align=center, inner sep=2.2pt},
    title/.style={font=\fontfamily{phv}\fontsize{7.4}{8.4}\selectfont\bfseries},
    btitle/.style={font=\fontfamily{phv}\fontsize{6.2}{7.0}\selectfont\bfseries},
    note/.style={font=\fontfamily{phv}\fontshape{sl}\fontsize{5.6}{6.4}\selectfont},
    desc/.style={font=\fontfamily{phv}\fontsize{5.5}{6.4}\selectfont, align=center},
    stage/.style={rounded corners=1.2pt, draw=black!40, line width=0.35pt,
                  inner sep=1.4pt, minimum width=0.62cm,
                  font=\fontfamily{phv}\fontsize{5.3}{5.9}\selectfont},
    num/.style={circle, fill=black, text=white, inner sep=0pt, minimum size=8.4pt,
                font=\fontfamily{phv}\fontsize{5.6}{5.6}\selectfont\bfseries},
    flow/.style={->, line width=0.75pt, black!75},
  ]
  \definecolor{pfill}{RGB}{248,203,173}  \definecolor{ptext}{RGB}{132,60,12}
  \definecolor{preg}{RGB}{253,244,237}   \definecolor{pdraw}{RGB}{201,132,91}
  \definecolor{bfill}{RGB}{186,205,235}  \definecolor{btext}{RGB}{28,53,94}
  \definecolor{breg}{RGB}{236,241,249}   \definecolor{bdraw}{RGB}{72,94,126}
  \definecolor{nfill}{RGB}{46,60,79}
  \definecolor{rfill}{RGB}{251,222,219}  \definecolor{rdraw}{RGB}{210,78,78}
  \definecolor{rtext}{RGB}{178,24,24}
  \definecolor{gfill}{RGB}{232,234,237}  \definecolor{gdraw}{RGB}{130,138,148}
  \definecolor{cpucol}{RGB}{214,234,214}
  \definecolor{memcol}{RGB}{217,228,241}
  \definecolor{gpucol}{RGB}{252,236,186}
  \definecolor{okgreen}{RGB}{34,139,34}
  \definecolor{befill}{RGB}{226,214,242}  \definecolor{bedraw}{RGB}{112,78,160}  \definecolor{betext}{RGB}{72,40,120}

  \draw[card, fill=preg, draw=pdraw] (0.00,3.95) rectangle (17.40,6.20);
  \begin{scope}[yshift=-0.15cm]
  \node[title, text=ptext, anchor=west] at (0.20,6.10)
       {1. Offline: Automatic Deadline Discovery};
  \node[anchor=east, fill=pdraw, text=white, rounded corners=1.5pt, inner xsep=3pt, inner ysep=1.6pt,
        font=\fontfamily{phv}\fontsize{6.2}{7.0}\selectfont\bfseries] at (17.20,6.10)
       {In a Physical AI Simulator, Once per Group of Tasks};

  \draw[box, fill=white, draw=pdraw!80] (0.20,4.30) rectangle (3.50,5.92);
  \node[num] at (0.40,5.74) {1};
  \node[btitle, text=ptext, anchor=west] at (0.58,5.74) {Workload File};
  \draw[rounded corners=1pt, fill=gfill!45, draw=gdraw!70, line width=0.35pt] (0.35,4.45) rectangle (3.35,5.58);
  \node[anchor=north west, align=left, inner sep=0pt,
        font=\fontfamily{pcr}\fontsize{4.9}{7.4}\selectfont] at (0.45,5.47)
       {nav2-controller:\\
        \ \ rate\_hz: 30\\
        \ \ stages:\\
        \ \ - procs: [controller\_server]};

  \draw[box, fill=white, draw=pdraw!80] (4.00,4.30) rectangle (6.90,5.92);
  \node[num] at (4.20,5.74) {2};
  \node[btitle, text=ptext, anchor=west] at (4.38,5.74) {Dependency Finder};
  \draw[rounded corners=2pt, densely dashed, draw=rdraw, line width=0.5pt, fill=rfill!40]
       (4.25,4.92) rectangle (5.90,5.52);
  \node[circle, draw=bdraw, fill=bfill, line width=0.45pt, inner sep=0pt, minimum size=0.32cm,
        font=\fontfamily{phv}\fontsize{4.9}{4.9}\selectfont\bfseries, text=btext] (p1) at (4.62,5.30) {P1};
  \node[circle, draw=bdraw, fill=bfill, line width=0.45pt, inner sep=0pt, minimum size=0.32cm,
        font=\fontfamily{phv}\fontsize{4.9}{4.9}\selectfont\bfseries, text=btext] (p2) at (5.53,5.30) {P2};
  \node[circle, draw=bdraw, fill=bfill, line width=0.45pt, inner sep=0pt, minimum size=0.32cm,
        font=\fontfamily{phv}\fontsize{4.9}{4.9}\selectfont\bfseries, text=btext] (p3) at (6.40,5.30) {P3};
  \draw[->, line width=0.5pt, black!70] (p1) -- (p2);
  \node[note, text=rtext, inner sep=0pt, font=\fontfamily{phv}\fontshape{sl}\fontsize{4.9}{5.3}\selectfont]
       at (5.075,5.02) {one group};
  \node[desc, text=black!80, inner sep=0pt] at (5.45,4.60)
       {Groups pipelines where one\\consumes the output of another};

  \draw[box, fill=rfill, draw=rdraw, line width=0.65pt] (7.40,4.30) rectangle (10.60,5.92);
  \node[num] at (7.60,5.74) {3};
  \fill[rdraw] (7.92,5.74) circle (4.4pt);
  \fill[white] (7.874,5.676) rectangle (7.907,5.804);
  \fill[white] (7.933,5.676) rectangle (7.966,5.804);
  \node[btitle, text=rtext, anchor=west] at (8.12,5.74) {Pause Injector};
  \node[desc, text=rtext!85!black, inner sep=0pt, font=\fontfamily{phv}\fontsize{5.2}{6.2}\selectfont] at (9.00,5.25)
       {Pauses the processes of each group\\for $d$\,ms once per frame};
  \fill[bdraw!80, rounded corners=0.8pt] (7.775,4.70) rectangle (8.325,4.88);
  \fill[rdraw!45]                        (8.325,4.70) rectangle (8.775,4.88);
  \fill[bdraw!80, rounded corners=0.8pt] (8.775,4.70) rectangle (9.325,4.88);
  \fill[rdraw!45]                        (9.325,4.70) rectangle (9.775,4.88);
  \fill[bdraw!80, rounded corners=0.8pt] (9.775,4.70) rectangle (10.225,4.88);
  \foreach \cx in {8.55, 9.55}
    \node[text=rtext, font=\fontfamily{phv}\fontsize{5.6}{6.0}\selectfont\bfseries] at (\cx,4.79) {$d$};
  \draw[line width=0.35pt, black!55] (7.775,4.60) -- (8.775,4.60);
  \draw[line width=0.35pt, black!55] (7.775,4.57) -- (7.775,4.63) (8.775,4.57) -- (8.775,4.63);
  \node[note, text=black!60, inner sep=0pt, font=\fontfamily{phv}\fontshape{sl}\fontsize{4.9}{5.3}\selectfont,
        anchor=north] at (8.275,4.53) {one frame};

  \draw[box, fill=white, draw=pdraw!80] (12.10,4.30) rectangle (17.20,5.92);
  \node[num] at (12.30,5.74) {4};
  \node[btitle, text=ptext, anchor=west] at (12.48,5.74) {Success Check};
  \fill[okgreen!9] (12.62,4.66) rectangle (14.64,5.50);
  \fill[rfill!55]  (14.64,4.66) rectangle (16.66,5.50);
  \draw[->, line width=0.5pt, black!70] (12.62,4.66) -- (16.80,4.66);
  \draw[->, line width=0.5pt, black!70] (12.62,4.66) -- (12.62,5.54);
  \node[rotate=90, text=black!75, font=\fontfamily{phv}\fontsize{5.1}{5.5}\selectfont]
       at (12.45,5.08) {Task Success};
  \node[text=black!75, font=\fontfamily{phv}\fontsize{5.1}{5.5}\selectfont]
       at (14.64,4.49) {Injected pause $d$};
  \draw[densely dashed, line width=0.5pt, okgreen!80!black] (12.62,5.24) -- (16.66,5.24);
  \node[note, text=okgreen!75!black, anchor=north west, inner sep=1pt,
        font=\fontfamily{phv}\fontshape{sl}\fontsize{4.9}{5.3}\selectfont]
       at (12.70,5.22) {Check Limit};
  \draw[line width=1.05pt, bdraw, line join=round, line cap=round]
       (12.70,5.42) -- (13.64,5.41) -- (14.64,5.31) -- (15.66,4.98) -- (16.62,4.74);
  \draw[densely dotted, line width=0.55pt, rtext] (14.64,5.31) -- (14.64,4.66);
  \fill[rtext] (14.64,5.31) circle (1.7pt);
  \draw[rtext, line width=0.6pt] (14.64,5.31) circle (3.3pt);
  \node[text=rtext, anchor=east, font=\fontfamily{phv}\fontsize{5.6}{6.0}\selectfont\bfseries]
       at (14.57,4.80) {$d^*_p$};

  \draw[flow] (3.50,5.11) -- (4.00,5.11);
  \draw[flow] (6.90,5.11) -- (7.40,5.11);
  \draw[flow] (10.60,5.30) -- (12.10,5.30);
  \draw[flow] (12.10,4.92) -- (10.60,4.92);
  \node[note, text=black!70, inner sep=0.5pt,
        font=\fontfamily{phv}\fontshape{sl}\fontsize{4.9}{5.3}\selectfont]
       at (11.35,4.76) {next (larger) $d$};
  \end{scope}

  \draw[->, line width=1.25pt, rtext] (12.60,4.15) -- (12.60,3.02);
  \node[pill, fill=rfill, draw=rdraw, line width=0.55pt, text=rtext,
        font=\fontfamily{phv}\fontsize{6.4}{7.2}\selectfont\bfseries,
        inner xsep=6pt, inner ysep=1.8pt]
        (dl) at (12.60,3.72) {Discovered Deadline $D_p$ = work + $d^*_p$};
  \node[num] at ($(dl.west)+(-0.22,0)$) {5};
  \node[note, text=rtext!85!black, anchor=west, align=left,
        font=\fontfamily{phv}\fontshape{sl}\fontsize{5.0}{5.6}\selectfont]
       at ($(dl.east)+(0.12,0)$) {work: 99th percentile of\\its CPU time per frame};

  \draw[card, fill=breg, draw=bdraw] (0.00,0.00) rectangle (17.40,3.50);
  \node[title, text=btext, anchor=west] at (0.20,3.25)
       {2. Online: Slack-Driven Cooperative Scheduling};
  \node[anchor=east, fill=bdraw, text=white, rounded corners=1.5pt, inner xsep=3pt, inner ysep=1.6pt,
        font=\fontfamily{phv}\fontsize{6.2}{7.0}\selectfont\bfseries] at (17.20,3.25) {Edge Server};

  \draw[box, fill=white, draw=bdraw!55, line width=0.5pt] (0.20,2.08) rectangle (5.60,3.02);
  \node[btitle, text=btext] at (1.62,2.86) {Pipeline $p$};
  \node[stage, fill=cpucol] (s1) at (0.70,2.50) {Sense};
  \node[stage, fill=gpucol] (s2) at (1.62,2.50) {Infer};
  \node[stage, fill=cpucol] (s3) at (2.54,2.50) {Act};
  \draw[->, line width=0.45pt, black!65] (s1) -- (s2);
  \draw[->, line width=0.45pt, black!65] (s2) -- (s3);
  \foreach \sx/\stx in {0.70/{$D_{p,1}$}, 1.62/{GPU request}, 2.54/{$D_{p,3}$}}
    \node[note, text=black!65, font=\fontfamily{phv}\fontshape{sl}\fontsize{4.9}{5.3}\selectfont]
         at (\sx,2.21) {\stx};
  \node[pill, fill=befill, draw=bedraw, line width=0.55pt, text=betext, align=center,
        minimum width=2.40cm, inner ysep=2.6pt,
        font=\fontfamily{phv}\fontsize{5.6}{6.2}\selectfont]
        at (4.25,2.535) {\textbf{Best-Effort Workloads}\\[1.2pt]
        {\fontshape{sl}\fontsize{5.0}{5.6}\selectfont LLM planner, vector search}};

  \draw[box, fill=bfill!45, draw=bdraw!75, line width=0.5pt] (6.05,2.08) rectangle (14.95,3.02);
  \node[btitle, text=btext, anchor=west] at (6.15,2.88) {Deadline Manager};
  \foreach \xa/\xw/\nn/\ta/\tb in {
      6.15/2.00/6/{Finds Processes}/{by name},
      8.30/2.30/7/{CPU Time per Frame}/{from the CPU scheduler}} {
    \draw[rounded corners=1.8pt, fill=white, draw=bdraw!60, line width=0.45pt]
         (\xa,2.16) rectangle (\xa+\xw,2.72);
    \node[num] at (\xa+0.19,2.44) {\nn};
    \node[align=center, text=btext, inner sep=0pt,
          font=\fontfamily{phv}\fontsize{5.0}{6.0}\selectfont] at (\xa+0.18+\xw/2,2.44)
         {\textbf{\ta}\\\tb};
  }
  \draw[->, line width=0.5pt, bdraw] (8.15,2.44) -- (8.30,2.44);
  \draw[->, line width=0.5pt, bdraw] (10.60,2.44) -- (10.75,2.44);
  \draw[rounded corners=1.8pt, fill=white, draw=bdraw!60, line width=0.45pt] (10.75,2.16) rectangle (14.85,2.72);
  \node[num] at (10.94,2.44) {8};
  \node[align=center, text=btext, inner sep=0pt,
        font=\fontfamily{phv}\fontsize{5.0}{6.0}\selectfont] at (11.83,2.44)
       {\textbf{Splits $D_p$}\\into sub-deadlines};
  \fill[cpucol] (12.78,2.44) rectangle (13.18,2.54);
  \fill[gpucol] (13.18,2.44) rectangle (13.86,2.54);
  \fill[cpucol] (13.86,2.44) rectangle (14.56,2.54);
  \draw[black!50, line width=0.35pt] (12.78,2.44) rectangle (14.56,2.54);
  \draw[<->, >={Stealth[length=2.2pt]}, line width=0.4pt, btext] (12.78,2.635) -- (14.56,2.635);
  \node[fill=white, inner sep=0.5pt, text=btext, font=\fontfamily{phv}\fontsize{5.0}{5.4}\selectfont]
       at (13.67,2.635) {$D_p$};
  \foreach \tx/\tl in {13.18/{$D_{p,1}$}, 13.86/{$D_{p,2}$}, 14.56/{$D_{p,3}$}} {
    \draw[rtext, line width=0.55pt] (\tx,2.41) -- (\tx,2.57);
    \node[anchor=north, inner sep=0.3pt, text=rtext, font=\fontfamily{phv}\fontsize{4.4}{4.8}\selectfont]
         at (\tx,2.40) {\tl};
  }

  \draw[box, fill=bfill, draw=bdraw, line width=0.6pt] (15.40,2.08) rectangle (17.20,3.02);
  \node[align=center, text=btext, font=\fontfamily{phv}\fontsize{7.0}{7.8}\selectfont\bfseries]
       at (16.30,2.55) {Per-Pipeline\\Slack};

  \draw[flow, bdraw] (5.60,2.55) -- (6.05,2.55);
  \draw[flow, bdraw] (14.95,2.55) -- (15.40,2.55);

  \draw[rounded corners=2.5pt, fill=nfill, draw=nfill] (0.20,0.78) rectangle (17.20,1.80);
  \node[text=white, anchor=west,
        font=\fontfamily{phv}\fontsize{6.8}{7.6}\selectfont\bfseries]
        at (0.38,1.40) {Cooperative Scheduler};
  \node[note, text=white!80!nfill, anchor=west] at (0.38,1.12) {Acts on per-pipeline slack};
  \foreach \xa/\xb/\cl/\nn/\ttl/\tg/\txt in {
      3.20/7.80/cpucol/9/{CPU Scheduler}/{sched\_ext}/{Runs pipeline threads ahead of best-effort\\threads; the least-slack thread first},
      7.95/12.55/memcol/10/{Memory Throttler}/{}/{Throttles memory-intensive best-effort\\threads while a pipeline has $<$20\,ms of slack},
      12.70/17.05/gpucol/11/{GPU Scheduler}/{LD\_PRELOAD}/{Lets best-effort GPU kernels share the GPU;\\defers them when a GPU request lacks slack}} {
    \draw[rounded corners=1.8pt, fill=\cl, draw=black!55, line width=0.5pt]
         (\xa,0.86) rectangle (\xb,1.72);
    \node[num] at (\xa+0.20,1.55) {\nn};
    \node[btitle, text=black!90, anchor=west] at (\xa+0.36,1.55) {\ttl};
  }
  \tikzset{lbl/.style={inner sep=0pt, text=black!70, font=\fontfamily{phv}\fontshape{sl}\fontsize{4.7}{5.1}\selectfont},
           phr/.style={align=center, inner sep=0pt, text=black!85, font=\fontfamily{phv}\fontsize{5.2}{6.1}\selectfont}}
  \draw[fill=white, draw=black!60, line width=0.45pt, rounded corners=0.6pt] (3.36,0.99) rectangle (3.76,1.25);
  \foreach \px in {3.44,3.56,3.68} {\draw[black!60, line width=0.35pt] (\px,0.94) -- (\px,0.99) (\px,1.25) -- (\px,1.30);}
  \node[inner sep=0pt, text=black!80, font=\fontfamily{phv}\fontsize{4.3}{4.7}\selectfont\bfseries] at (3.56,1.12) {CPU};
  \draw[->, line width=0.45pt, black!65] (4.00,1.12) -- (3.80,1.12);
  \foreach \qx/\qf/\qd/\sl in {4.04/bfill/bdraw/0.06, 4.42/bfill/bdraw/0.20, 4.80/befill/bedraw/0, 5.18/befill/bedraw/0} {
    \draw[fill=\qf, draw=\qd, line width=0.45pt, rounded corners=0.8pt] (\qx,1.02) rectangle (\qx+0.34,1.22);
    \ifdim \sl pt>0pt \fill[white] (\qx+0.05,1.09) rectangle (\qx+0.05+\sl,1.15); \fi
  }
  \node[lbl] at (4.40,0.95) {pipeline};
  \node[lbl] at (5.16,0.95) {best-effort};
  \node[lbl, anchor=south, inner xsep=0.4pt] (lsl) at (4.21,1.30) {least slack};
  \draw[black!60, line width=0.3pt] (lsl.south west) -- (4.09,1.15) -- (4.15,1.15) -- (lsl.south east);
  \node[phr] at (6.70,1.12) {Runs pipeline threads first,\\least-slack thread first};
  \fill[rfill!80] (9.20,0.92) rectangle (9.80,1.38);
  \draw[densely dashed, line width=0.45pt, rtext] (8.70,1.20) -- (10.12,1.20);
  \node[lbl, text=rtext, anchor=west] at (10.14,1.20) {20\,ms};
  \draw[line width=0.8pt, bdraw, line join=round] (8.70,1.34) -- (9.00,1.31) -- (9.25,1.10) -- (9.65,1.08) -- (9.90,1.28) -- (10.12,1.33);
  \draw[fill=befill, draw=bedraw, line width=0.4pt] (8.70,0.95) -- (9.20,0.95) -- (9.20,0.975) -- (9.80,0.975) -- (9.80,0.95) -- (10.12,0.95) -- (10.12,1.03)
       -- (9.80,1.03) -- (9.80,1.005) -- (9.20,1.005) -- (9.20,1.03) -- (8.70,1.03) -- cycle;
  \node[lbl, anchor=east] at (8.66,1.32) {slack};
  \node[lbl, anchor=east] at (8.66,0.99) {memory};
  \node[phr] at (11.62,1.12) {Throttles best-effort\\memory at low slack};
  \node[inner sep=0pt, text=black!80, font=\fontfamily{phv}\fontsize{4.8}{5.2}\selectfont\bfseries, anchor=west] at (12.86,1.10) {GPU};
  \draw[->, line width=0.4pt, black!55] (13.22,0.95) -- (15.12,0.95);
  \node[inner sep=0pt, anchor=west, text=black!70, font=\fontsize{5.4}{5.8}\selectfont] at (15.15,0.95) {$t$};
  \draw[fill=bfill, draw=bdraw, line width=0.4pt] (13.27,1.13) rectangle (13.80,1.25);
  \draw[fill=befill, draw=bedraw, line width=0.4pt] (13.32,0.99) rectangle (13.75,1.11);
  \draw[fill=bfill, draw=rtext, line width=0.7pt] (14.05,1.13) rectangle (14.55,1.25);
  \draw[bedraw, densely dashed, line width=0.4pt] (14.08,0.99) rectangle (14.50,1.11);
  \draw[fill=befill, draw=bedraw, line width=0.4pt] (14.64,0.99) rectangle (15.06,1.11);
  \draw[->, >={Stealth[length=2pt]}, line width=0.5pt, rtext] (14.36,1.05) -- (14.62,1.05);
  \node[lbl, anchor=south] at (13.535,1.26) {share};
  \node[lbl, anchor=south, text=rtext] at (14.30,1.26) {defer};
  \node[phr] at (16.14,1.12) {Shares the GPU,\\defers at low slack};
  \foreach \xb/\tg in {7.80/{sched\_ext}, 17.05/{LD\_PRELOAD}}
    \node[anchor=east, fill=nfill, text=white, rounded corners=1pt, inner xsep=1.6pt, inner ysep=1.1pt,
          font=\fontfamily{pcr}\fontseries{b}\fontsize{5.4}{5.8}\selectfont]
         at (\xb-0.07,1.55) {\tg};
  \draw[flow, bdraw] (16.30,2.08) -- (16.30,1.80);

  \draw[box, fill=white, draw=okgreen!70!black] (0.20,0.14) rectangle (8.55,0.58);
  \draw[box, fill=white, draw=okgreen!70!black] (8.85,0.14) rectangle (17.20,0.58);
  \foreach \cx/\nm/\txt in {4.475/oc1/{Every pipeline is protected}, 13.125/oc2/{Best-effort workloads use slack}} {
    \node[text=black!85, text height=4.3pt, text depth=1.1pt,
          font=\fontfamily{phv}\fontsize{5.4}{6.1}\selectfont\bfseries] (\nm) at (\cx,0.36) {\txt};
    \fill[okgreen!80!black] ($(\nm.west)+(-0.14,0)$) circle (3.4pt);
    \draw[white, line width=0.75pt, line cap=round, line join=round]
         ($(\nm.west)+(-0.14,0)+(-1.7pt,0.1pt)$) -- ($(\nm.west)+(-0.14,0)+(-0.4pt,-1.3pt)$) -- ($(\nm.west)+(-0.14,0)+(1.8pt,1.5pt)$);
  }
  \draw[flow] (4.375,0.78) -- (4.375,0.58);
  \draw[flow] (13.025,0.78) -- (13.025,0.58);
\end{tikzpicture}

%% file: figures/impl_components.tex
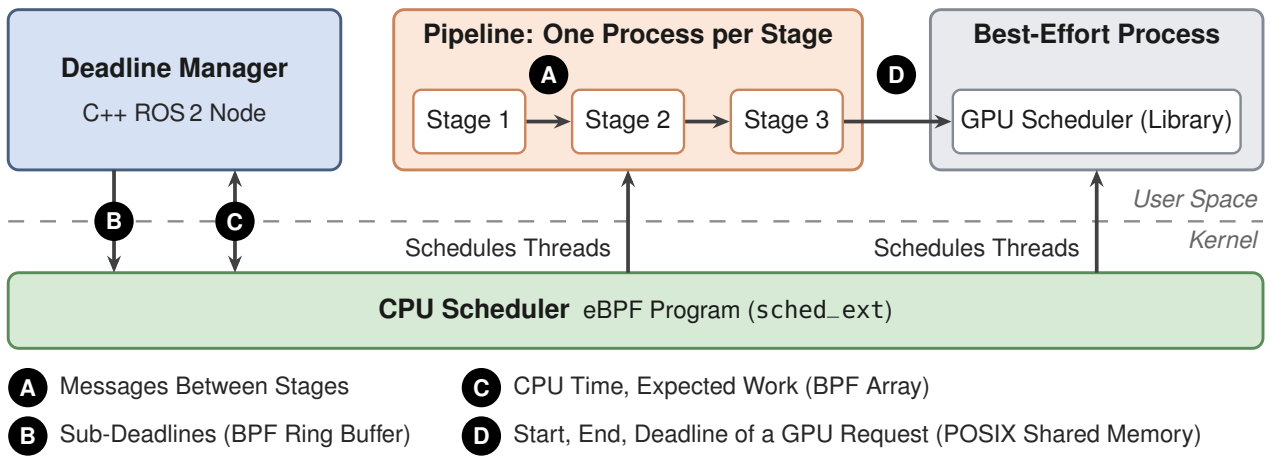
\begin{figure}[!h]
  \centering
  \newcommand{\icsub}{\fontfamily{phv}\fontsize{5.4}{6.1}\selectfont}
  \begin{tikzpicture}[
      x=1cm, y=1cm,
      font=\fontfamily{phv}\fontsize{6.2}{7.0}\selectfont,
      >={Stealth[length=3.2pt, width=2.6pt]},
      card/.style={rounded corners=2pt, line width=0.55pt},
      chip/.style={rounded corners=1.5pt, line width=0.45pt, align=center, inner sep=1.5pt,
                   minimum height=0.42cm, fill=white, text=black!90,
                   font=\fontfamily{phv}\fontsize{5.6}{6.3}\selectfont},
      ttl/.style={font=\fontfamily{phv}\fontsize{6.0}{6.7}\selectfont\bfseries, text=black!90, inner sep=1pt},
      lab/.style={font=\fontfamily{phv}\fontsize{5.4}{6.1}\selectfont, text=black!85, inner sep=1pt},
      band/.style={font=\fontfamily{phv}\fontshape{sl}\fontsize{5.4}{6.2}\selectfont, text=black!60, inner sep=1pt},
      icstep/.style={circle, fill=black, text=white, inner sep=0.7pt, minimum size=0.26cm,
                     font=\fontfamily{phv}\fontsize{5.2}{5.2}\selectfont\bfseries},
      flow/.style={->, line width=0.7pt, black!75},
    ]
    \definecolor{icBlue}{RGB}{186,205,235}  \definecolor{icBlueD}{RGB}{72,94,126}
    \definecolor{icOrange}{RGB}{248,203,173} \definecolor{icOrangeD}{RGB}{201,132,91}
    \definecolor{icGray}{RGB}{232,234,237}  \definecolor{icGrayD}{RGB}{130,138,148}
    \definecolor{icGreen}{RGB}{214,234,214} \definecolor{icGreenD}{RGB}{90,140,90}
    \draw[card, fill=icBlue!60, draw=icBlueD]     (0.00,1.30) rectangle (2.20,2.36);
    \node[ttl] at (1.10,1.96) {Deadline Manager};
    \node[lab] at (1.10,1.68) {C++ ROS\,2 Node};
    \draw[card, fill=icOrange!45, draw=icOrangeD] (2.55,1.30) rectangle (5.65,2.36);
    \node[ttl, anchor=north] at (4.10,2.31) {Pipeline: One Process per Stage};
    \node[chip, draw=icOrangeD, minimum width=0.74cm] (s1) at (3.05,1.62) {Stage 1};
    \node[chip, draw=icOrangeD, minimum width=0.74cm] (s2) at (4.10,1.62) {Stage 2};
    \node[chip, draw=icOrangeD, minimum width=0.74cm] (s3) at (5.15,1.62) {Stage 3};
    \draw[flow] (s1) -- (s2);  \draw[flow] (s2) -- (s3);
    \node[icstep] at (3.575,1.93) {A};
    \draw[card, fill=icGray, draw=icGrayD]        (6.10,1.30) rectangle (8.30,2.36);
    \node[ttl, anchor=north] at (7.20,2.31) {Best-Effort Process};
    \node[chip, draw=icGrayD, minimum width=1.90cm] (gpu) at (7.20,1.62) {GPU Scheduler (Library)};
    \draw[flow] (s3) -- (gpu);
    \node[icstep] at (5.875,1.93) {D};
    \draw[dashed, line width=0.45pt, black!45] (0,0.96) -- (8.3,0.96);
    \node[band, anchor=south east] at (8.30,0.98) {User Space};
    \node[band, anchor=north east] at (8.30,0.94) {Kernel};
    \draw[card, fill=icGreen, draw=icGreenD] (0.00,0.12) rectangle (8.30,0.62);
    \node[ttl] at (4.15,0.37) {CPU Scheduler\enspace{\icsub\mdseries eBPF Program (\texttt{sched\_ext})}};
    \draw[flow] (0.70,1.30) -- (0.70,0.62);        \node[icstep] at (0.70,0.96) {B};
    \draw[flow, <->] (1.50,1.30) -- (1.50,0.62);   \node[icstep] at (1.50,0.96) {C};
    \draw[flow] (4.10,0.62) -- (4.10,1.30);
    \node[lab, anchor=east, fill=white] at (4.03,0.79) {Schedules Threads};
    \draw[flow] (7.20,0.62) -- (7.20,1.30);
    \node[lab, anchor=east, fill=white] at (7.13,0.79) {Schedules Threads};
    \node[icstep] at (0.13,-0.14) {A};  \node[lab, anchor=west] at (0.30,-0.14) {Messages Between Stages};
    \node[icstep] at (0.13,-0.46) {B};  \node[lab, anchor=west] at (0.30,-0.46) {Sub-Deadlines (BPF Ring Buffer)};
    \node[icstep] at (3.13,-0.14) {C};  \node[lab, anchor=west] at (3.30,-0.14) {CPU Time, Expected Work (BPF Array)};
    \node[icstep] at (3.13,-0.46) {D};  \node[lab, anchor=west] at (3.30,-0.46) {Start, End, Deadline of a GPU Request (POSIX Shared Memory)};
  \end{tikzpicture}
  \caption{Components of the Phoenix implementation and their interfaces
    (A--D).}
  \label{fig:design:impl}
\end{figure}

%% file: sections/methodology.tex
\section{Evaluation}
\label{sec:eval}
\subsection{Methodology}
\label{sec:method}

\noindent\textbf{Edge server.} \chg{Without loss of generality, we evaluate Phoenix on an edge server (\S\ref{sec:intro}).}
Our edge server has an Intel Core i9-14900K CPU
(8 performance cores (P-cores) and 16 efficiency cores, up to 6.0\,GHz), 32\,GB of
memory, and an AMD Radeon AI PRO R9700 GPU with 32\,GB of memory. It runs
Ubuntu 24.04.
Two threads on the same physical core compete for its execution units and
private caches.
Real-time setup guides for industrial and robot systems therefore disable
simultaneous multithreading (SMT)~\cite{intel2023eci,congatec2024an40} or keep
the second hardware thread of each real-time core idle~\cite{autoware2026rteval}.
To make our timing measurements repeatable, we disable SMT.

\begin{draft}
\noindent\textbf{Measurement setup of the VLA runs.}
In the runs of \pf{\S\ref{sec:mot:schedulers}} and \S\ref{sec:eval:main}, $\pi_{0.5}$ runs
the first 5 LIBERO-Spatial tasks with a 300\,ms deadline, and the FAISS job
searches an index of 1 million vectors. Every measured window lasts 300\,s, and
all jobs run on the 8 P-cores.
\end{draft}

\begin{draft}
\noindent\textbf{Run configurations.}
A run has four
parts. (1)~\emph{Deadline-based pipelines}: $\pi_{0.5}$ (300\,ms per action
chunk) and one or two ORB-SLAM3 instances (monocular, TUM RGB-D input at 30
frames per second).
(2)~\emph{Best-effort CPU jobs}:
A FAISS vector search (4 threads), two x264 encoders of
30 frames per second camera streams, and a zstd compressor run next to the
pipelines. With the GPU task planner, the pipelines and these jobs keep
about 7 of the 8 cores busy under VLA priority. (3)~\emph{GPU tenants}: $\pi_{0.5}$ and
a best-effort 7B-parameter LLM task planner under one GPU scheduler
(\S\ref{sec:mot:schedulers}). (4)~The \emph{CPU scheduler}, one of the five of
\S\ref{sec:mot:schedulers}: EEVDF, \texttt{scx\_lavd}~\cite{min2026lavd},
\texttt{SCHED\_DEADLINE}, VLA priority, or SLAM priority. VLA priority runs
$\pi_{0.5}$ at \texttt{SCHED\_FIFO} priority~50 and every other thread under
EEVDF. SLAM priority also runs every ORB-SLAM3 instance at priority~60.
\texttt{SCHED\_DEADLINE} covers one thread in each of the five processes of
$\pi_{0.5}$ (5 of its 167 threads); admission control accepts at most 8.
Phoenix registers
$\pi_{0.5}$ and every ORB-SLAM3 instance with the deadlines above and runs every
other thread as best-effort work.
\end{draft}

\noindent\textbf{Baselines.}
Our port of UrgenGo~\cite{zhu2025urgengo} differs from UrgenGo in two ways.
(1)~It estimates the remaining time of $\pi_{0.5}$ from the profiled end-to-end
plan time of $\pi_{0.5}$ alone (195\,ms) instead of from per-kernel times,
because UrgenGo's per-kernel table requires CUDA. Like the table, this time is
not inflated by GPU sharing. (2)~It keeps a late $\pi_{0.5}$ plan at its
priority until the plan finishes, instead of abandoning the late chain at its
next task boundary, because the robot needs the output of every plan.
Our port of LithOS~\cite{coppock2025lithos} differs from LithOS in four ways.
(1)~$\pi_{0.5}$ owns all 64 compute units, and the LLM task planner only borrows
idle ones. (2)~Our port splits only the planner's kernels that run on borrowed
compute units into short pieces. (3)~It gives each kernel all compute units of
its workload, instead of only the units the kernel needs
(\emph{right-sizing}). (4)~It keeps the GPU at full frequency.
Our port of Orion~\cite{strati2024orion} differs from Orion in three ways.
(1)~It classifies each kernel of the LLM task planner as compute-bound or
memory-bound from the kernel's launch parameters (e.g., grid size, shared memory) instead of from profiler counters, because the AMD GPU profiler
does not run reliably with our GPU driver. (2)~The planner runs without HIP
graphs, because Orion decides for each kernel, and one graph launch hides all
kernels of the graph. (3)~Our port limits the outstanding best-effort GPU
work to 2.5\% of the 300\,ms deadline of $\pi_{0.5}$ instead of 2.5\% of the
request time.

%% file: sections/evaluation.tex
\subsection[Deadline Misses, Task Success, and Best-Effort Throughput]{Deadline Misses, Task Success, and\\Best-Effort Throughput}
\label{sec:eval:main}
\input{sections/eval_results}
\subsection{Overhead Analysis}
\label{sec:eval:overhead}
\begin{draft}
We evaluate three costs of Phoenix: (i)~the CPU time of the CPU scheduler
and the deadline manager, (ii)~the CPU time that the slack gate adds to each
GPU kernel launch, and (iii)~the time the offline profiler takes to discover
the deadlines.

\noindent\textbf{CPU scheduler and deadline manager.} We measure the CPU
scheduler with the kernel's BPF statistics in a 300\,s run. Its
BPF programs use 18.2\% of one core (2.3\% of the eight managed cores),
1.3\,$\mu$s per scheduling call on average, and 16.4\% without the least-slack
rule. These values are upper bounds, because the BPF statistics add their own
cost to every call.
The deadline manager uses 0.07 of one core (0.9\% of the eight
managed cores) in the runs of Table~\ref{tab:eval:wcsuccess}.
\end{draft}
\begin{draft}
\noindent\textbf{Slack gate.} We measure 20,001 GPU kernel launches to a HIP
runtime that returns at once. The slack gate adds 1.6\,$\mu$s of CPU time to
the median launch (REEF-lite: 0.9\,$\mu$s).

\noindent\textbf{Offline profiler.} The offline profiler runs once per
workload, before deployment. It takes 1.9--6.1\,h per workload: 1.9\,h (9 rounds) for $\pi_{0.5}$ in LIBERO-10, 3.3\,h (71
rounds of one mission each) for the three Nav2 pipelines, and 6.1\,h (29
rounds of 600\,s) for $\pi_{0.5}$ and ORB-SLAM3 in LIBERO-Spatial.

We conclude that Phoenix adds a small runtime cost (2.3\% and 0.9\% of the
eight managed cores for the CPU scheduler and the deadline manager), and that
the offline profiler takes at most 6.1\,h per workload, once before deployment.
\end{draft}

%% file: sections/eval_results.tex
\input{figures/eval_wc_schedulers_table}

\begin{draft}
We evaluate whether Phoenix protects three deadline-based pipelines that
share the edge server with best-effort work, and whether
Phoenix's low deadline miss rate translates into successful tasks.
Table~\ref{tab:eval:wcsuccess} compares seven CPU schedulers and two GPU schedulers in the
setup of Study~2 (\S\ref{sec:mot:schedulers}), with $\pi_{0.5}$ in LIBERO-Spatial under
wall-clock control. The GPU scheduler is REEF-lite for the Linux schedulers and the slack gate
for Phoenix (\S\ref{sec:design:gpu}). A \emph{deadline miss} of $\pi_{0.5}$ is an end-to-end
chunk time (\S\ref{sec:mot:pipelines}) over 300\,ms.

We make five key observations. First, only Phoenix and UrgenGo protect every pipeline:
4.6\% and 4.1\% of the end-to-end chunk times of $\pi_{0.5}$ exceed 300\,ms (Phoenix:
2.0--7.2\% per run), and 1.9\% and 1.7\% of the ORB-SLAM3 frames are late or dropped.

Second, each of the other seven schedulers leaves at least one pipeline unprotected.
VLA priority, LithOS, and Orion miss at most 1.3\% of the deadlines of $\pi_{0.5}$, but leave
42.1--43.6\% of the ORB-SLAM3 frames late or dropped. SLAM priority does the opposite (64.2\%
deadline misses, 0.3\% of the frames late or dropped). \texttt{SCHED\_DEADLINE}, EEVDF, and
\texttt{scx\_lavd} protect neither pipeline (91.6--100\% deadline misses, 40.1--51.4\% of the
frames late or dropped).

\phantomsection\label{sec:eval:success}Third, under Phoenix,
$\pi_{0.5}$ succeeds in \wcPhxSucc\% of its episodes (148 of 155), \wcPhxGapPiTop{} percentage
points more than under VLA priority and similar to UrgenGo (\wcUrgSucc\%). LithOS
and Orion reach a similar task success (95.8\% and 95.2\%) but do not protect ORB-SLAM3.
\end{draft}

\begin{draft}
Fourth, SLAM priority misses the deadline of $\pi_{0.5}$ because it delays the CPU stages around
the model call (Observation~2 in \S\ref{sec:mot:schedulers}). Under wall-clock control, the arm
runs one \emph{control step} (one action and the next observation) every 50\,ms. While
$\pi_{0.5}$ computes a new chunk, the arm executes 7.6--7.9 control steps of the previous chunk
under SLAM priority and 4.7--4.9 under VLA priority (mean per run). In runs where we fix this
number, $\pi_{0.5}$ succeeds in 94 of 100 episodes with 5 steps and in 82 of 100 episodes with 8
steps. Phoenix gives no pipeline a fixed rank: the working thread with the least slack runs
first (\S\ref{sec:design:cpu}), and the median time of the CPU stages is 9.5--9.6\,ms per run.

Fifth, of the two schedulers that protect every pipeline, Phoenix gives 18\% more throughput to the
LLM task planner than UrgenGo: 49.7 vs.\ 42.2 tokens/s. The slack gate lets the
planner share the GPU with $\pi_{0.5}$ while $\pi_{0.5}$ has slack (\S\ref{sec:design:gpu}).
\phantomsection\label{sec:eval:spare}To understand the benefit of the slack gate, we replace it with
REEF-lite. The LLM task planner drops from 49.7 to 40.5
tokens/s, and the median chunk of $\pi_{0.5}$ from 250.2 to 204.8\,ms.
Task success and late or dropped ORB-SLAM3 frames stay similar (95.2\% vs.\ 95.5\% and 2.2\% vs.\
1.9\%).
We conclude that, of the evaluated schedulers, only Phoenix and UrgenGo protect all three
deadline-based pipelines, and that Phoenix spends the slack of $\pi_{0.5}$ on the LLM task planner.
\end{draft}

\begin{draft}
\end{draft}

\begin{draft}
\phantomsection\label{sec:eval:be}\noindent\textbf{Best-effort throughput.}
We evaluate how much throughput the best-effort jobs lose when Phoenix protects
the deadline-based pipelines, in the runs of Table~\ref{tab:eval:wcsuccess}. We make two key
observations. First, the cost falls on FAISS, the best-effort job that causes the most LLC misses:
memory throttling (\S\ref{sec:design:mem}) limits or holds its threads while $\pi_{0.5}$ has little
slack. Relative to running alone, FAISS keeps 8\% of its throughput under Phoenix, 39\% under
UrgenGo, and 49\% under VLA priority. Second, the other best-effort jobs keep more throughput
under Phoenix than under UrgenGo: zstd keeps 44\% vs.\ 34\% of its throughput, and the LLM task
planner 63\% vs.\ 53\%. In exchange, $\pi_{0.5}$ computes 5\% fewer action chunks than under
UrgenGo (446 vs.\ 467 per 300\,s).
We conclude that the cost of protecting all three deadline-based pipelines with Phoenix falls on
the most memory-intensive workload (i.e., FAISS) and on the number of action chunks of $\pi_{0.5}$,
not on the other best-effort jobs.
\end{draft}

\begin{draft}
\phantomsection\label{sec:eval:learned:libero}\noindent\textbf{Discovered deadlines.} In LIBERO-10,
the discovered deadline of $\pi_{0.5}$ reaches the same task success as a manually set deadline of
300\,ms (89.8 vs.\ 89.7\%), without manual tuning. Both deadlines run with the jointly discovered
171\,ms deadline of ORB-SLAM3 (25 and 20 runs of 300\,s).
\end{draft}

\begin{draft}
\noindent\textbf{Navigation.} We run the Nav2 mission of
\S\ref{sec:design:profile}, in which a TurtleBot3 robot in Gazebo drives to two
goals, next to one ORB-SLAM3 instance (30 frames per second) and five
best-effort jobs, including FAISS and the LLM task planner. A mission succeeds when the
robot reaches both goals within 120\,s. Phoenix uses the discovered deadlines
of \S\ref{sec:design:profile} (63, 364, and 24\,ms for the controller, the
planner, and the control loop),
and the discovered
171\,ms for ORB-SLAM3.
We compare Phoenix with EEVDF and make
three key observations. First,
every mission succeeds under both schedulers.
Phoenix shortens the median mission time from 84.5\,s under EEVDF to
71.4\,s.
Second, Phoenix protects ORB-SLAM3:
only 0.14\% instead of 13.5\% of the processed frames are late, and ORB-SLAM3
drops 18.9\% instead of 70.1\% of its frames.
Third, this protection costs the best-effort jobs CPU time and makes the
control loop late more often. ORB-SLAM3 uses 0.66 instead of 0.22 CPUs, and the
best-effort jobs get 0.96 instead of 1.34 CPUs (FAISS: 1.66 instead of 2.55
queries per second). The control loop exceeds 20\,ms, twice its period, in
5.0\% instead of 2.3\% of the gaps between two of its outputs.
We conclude that, in navigation, Phoenix shortens the mission and protects ORB-SLAM3, at a
cost to the control loop and the best-effort jobs.
\end{draft}

%% file: figures/eval_wc_schedulers_table.tex
\begin{table}[t]
  \centering
  \caption{Different schedulers with two ORB-SLAM3 instances,
    over 4 to 8 runs of 300\,s. VLA priority: \fifoPi. SLAM priority: \fifoSlamPi. LithOS and Orion use VLA priority
    on the CPU and replace REEF-lite on the GPU.}
  \label{tab:eval:wcsuccess}
  \providecommand{\tgood}[1]{#1}
  \setlength{\tabcolsep}{1.1pt}
  \setlength{\aboverulesep}{0pt}
  \setlength{\belowrulesep}{0pt}
  \renewcommand{\arraystretch}{1.15}
  \scriptsize
  \resizebox{\columnwidth}{!}{\begin{tabular}{l|c|c|c|c|c|c|c|c||>{\columncolor{black!10}}c}
    \toprule
    \multicolumn{1}{c|}{\diagbox{Metric}{Scheduler}} & \begin{tabular}[c]{@{}c@{}}VLA\\priority\end{tabular} & LithOS & Orion & \begin{tabular}[c]{@{}c@{}}SLAM\\priority\end{tabular} & \begin{tabular}[c]{@{}c@{}}\texttt{SCHED\_}\\\texttt{DEADLINE}\end{tabular} & UrgenGo & EEVDF & \begin{tabular}[c]{@{}c@{}}\texttt{scx\_}\\\texttt{lavd}\end{tabular} & Phoenix \\
    \midrule
    Deadline misses (\%)        & \tgood{0.0} & \tgood{0.1} & \tgood{1.3} & 64.2   & 91.6 & \tgood{4.1} & 100.0 & 99.9 & \tgood{4.6} \\
    Task succ. (\%)             & 93.4 & \tgood{95.8} & \tgood{95.2} & 86.7   & 88.2 & \tgood{95.9} & 59.3 & 5.9  & \tgood{95.5} \\
    SLAM late/dropped (\%)                   & 42.1 & 43.4 & 43.6 & \tgood{0.3}    & 51.4 & \tgood{1.7} & 40.1 & 41.7 & \tgood{1.9} \\
    Planner (tokens/s)          & 47.6 & 38.5 & 47.7 & 35.0   & 53.4 & 42.2 & 55.1 & 59.0 & 49.7 \\
    Median chunk time (ms)      & 201.5 & 215.8 & 209.0 & 225.0 & 201.0 & 201.7 & 254.1 & 237.6 & 250.2 \\
    \begin{tabular}[c]{@{}l@{}}Median end-to-end\\chunk time (ms)\end{tabular} & 209.3 & 220.2 & 213.5 & 407.7 & 441.8 & 209.9 & 411.0 & 719.4 & 264.0 \\
    \bottomrule
  \end{tabular}}
\end{table}

%% file: sections/related.tex
\section{Related Work}
\label{sec:related}

To our knowledge, this is the first work to (1)~derive the end-to-end
deadline of each deadline-based pipeline from task success, by injecting delays
offline and profiling dependent pipelines together, and (2)~enforce these
deadlines on the CPU and the GPU together, with \emph{no} changes to the code of the workload, while scheduling best-effort work while the pipelines have enough slack.
We already evaluate several CPU and GPU schedulers in
\S\ref{sec:mot:schedulers} and compare them with Phoenix in \S\ref{sec:eval:main}.
In this section, we qualitatively compare Phoenix to other related prior works.

\noindent\textbf{Cooperative CPU-GPU scheduling.}
Prior works coordinate the CPU and GPU schedules of a task or pipeline by
one shared priority or deadline, for real-time DNN
inference~\cite{xiang2019dart,kang2021lalarand,ling2021rtmdl,ling2022blastnet,wang2024gcaps}
and for robotics and autonomous-driving
pipelines~\cite{suzuki2018roschg,enright2024paam,han2025xauto,zhu2025urgengo}.
However, these works have two limitations. First, they take manually-set
deadlines or fixed priorities from the developer. Second, they depend on
one framework (e.g., ROS~2), their own runtime, a modified GPU driver, or
modified models. In contrast, Phoenix discovers each pipeline's deadline
from task success and enforces it on the CPU, the memory, and the GPU,
without changes to the operating system kernel, the GPU driver, or the
framework.

\noindent\textbf{CPU and GPU schedulers.}
Many CPU~\cite{linux2026sched7,linux2026scheddeadline,min2026lavd} and
GPU~\cite{han2022reef,strati2024orion,coppock2025lithos,xiao2020antman,wu2023tgs,gujarati2020clockwork,zhang2023shepherd,nvidia2026mig,nvidia2026mps}
schedulers have been proposed to meet quality-of-service targets. However, they cannot
protect the end-to-end deadline of a pipeline, for two reasons. First, each
of them manages one resource (CPU or GPU) and is unaware of the other. Second, they do
not know which pipeline a thread or a GPU kernel belongs to, or how much
slack that pipeline has left. We evaluate the closest of them in
\S\ref{sec:mot:schedulers} and \S\ref{sec:eval:main}. In contrast,
Phoenix orders the threads and the GPU work of each pipeline by the
pipeline's slack on both resources.

\noindent\textbf{\chg{Co-running latency-critical and best-effort work.}}
Prior systems \chg{co-run latency-critical} services with best-effort jobs and
partition or throttle cores, caches, memory bandwidth, power, and I/O to
meet each service's latency
target~\cite{lo2015heracles,chen2019parties,patel2020clite,chen2023olpart,zhang2021sinan,fried2020caladan, foukas2021concordia}. These systems take latency
targets from the operator or the 5G specification, or set them at the knee
of a service's latency-load curve, which is a property of the server, not of
the task that uses the output. Moreover, they manage only host resources,
not the GPU. In contrast, Phoenix discovers each deadline from task
success and gives the slack of the pipelines to best-effort work.

\noindent\textbf{Deadline derivation.}
A number of control-scheduling works derive
periods, deadlines, and tolerable deadline misses of a control system by analytically calculating its behavior in the presence of input jitter~\cite{seto1996schedulability,cervin2003jitterbug,cervin2004jittermargin,pazzaglia2018beyond,maggio2020consecutive}. Safety Score~\cite{zhao2020safetyscore} derives the latency that an autonomous vehicle tolerates
from a kinematic safety model~\cite{zhao2020safetyscore}. These approaches
need a mathematical model of the system, which is infeasible in the context of robotics deployment given the complexity and variability of real-world environments.
By contrast,
Phoenix measures the delay that the task tolerates on the running
pipelines of a black-box policy, profiles dependent pipelines jointly
(\S\ref{sec:mot:learn}), and uses the result as the deadline.

VLALagBench~\cite{wen2026vlalagbench} also measures how a fixed, injected inference
latency lowers the task success of VLA policies on moving targets, and uses the
result to choose a policy's execution mode and action horizon for a given
inference system. Phoenix instead turns the delay that a pipeline tolerates
into a deadline and enforces it on a \chg{heterogeneous CPU-GPU system}, for VLA, SLAM, and
navigation pipelines. Moreover, we show that an
injected delay costs at least as much task success as a co-running workload that
causes the same delay.

\noindent\textbf{Real-time inference for robot policies.}
Several techniques, such as action chunking~\cite{zhao2023aloha,liu2025bid}, asynchronous execution~\cite{cadene2024lerobot,shukor2025smolvla,black2025rtc,tang2025vlash} and
delay-aware training and correction~\cite{black2025ttrtc,sendai2025a2c2,wang2026remac}
have been proposed to allow robots to keep acting while their next actions are being computed. These techniques are
complementary to Phoenix, as they increase the delay that a task can tolerate, while Phoenix ensures that the actual delay remains within the tolerated limit.

%% file: sections/conclusion.tex
\section{Conclusion}
\label{sec:conclusion}

\begin{draft}
We introduce Phoenix, a cooperative CPU-GPU scheduler that discovers each
deadline offline from task success and replaces priority with per-pipeline
slack online. \chg{Phoenix is applicable to a heterogeneous CPU-GPU system on a robot, on an edge server, or
in the cloud.} On an edge server, Phoenix reduces late or
dropped SLAM frames from \wcPiTopSlam\% (fixed VLA priority) to \wcPhxSlam\%,
and raises task success from \wcBothSucc\% (fixed SLAM priority) to
\wcPhxSucc\%. Discovered deadlines lead to the same task success as manually
set ones (89.8\% vs.\ 89.7\%). We will open-source Phoenix and our
delay-injection harness upon publication.
\end{draft}